\documentclass{article}

\usepackage{microtype}
\usepackage{graphicx}
\usepackage{subcaption}
\usepackage{booktabs} 
\usepackage{xspace}

\usepackage{amsmath}
\usepackage{amssymb}

\usepackage{tikz}

\usepackage{algpseudocode}

\usepackage{hyperref}
   \hypersetup{colorlinks=true, citecolor=purple, linkcolor=violet, urlcolor=purple}

\usepackage{cuted}
\usepackage{capt-of}

\usepackage[preprint]{tangra}
\AtBeginDocument{}
\usepackage{xcolor}
\usepackage{pifont}

\usepackage{tcolorbox}
\newcommand{\observation}[2]{\begin{tcolorbox}[colback=white,colframe=black,boxrule=0.5pt,arc=1.5pt,left=4pt,right=4pt,top=2pt,bottom=2pt,boxsep=0pt,before={\par\vspace{-2pt}\noindent},after={\par\vspace{-1pt}}]\textbf{Observation #1:} \textit{#2}\end{tcolorbox}}

\newcommand{\algphase}[1]{%
  \Statex {\color{black!55}\textit{// #1}}%
}

\newcommand{\sg}{\texttt{ShareGPT}\xspace}
\newcommand{\lb}{\texttt{LongBench}\xspace}
\newcommand{\wt}{\texttt{WikiText}\xspace}

\newcommand{\SG}{\texttt{SG}\xspace}
\newcommand{\LB}{\texttt{LB}\xspace}
\newcommand{\WT}{\texttt{WT}\xspace}
\newcommand{\gsm}{\texttt{GSM8K}\xspace}
\newcommand{\human}{\texttt{HumanEval}\xspace}

\newcommand{\piqa}{\texttt{PIQA}\xspace}
\newcommand{\winogrande}{\texttt{WinoGrande}\xspace}
\newcommand{\hellaswag}{\texttt{HellaSwag}\xspace}
\newcommand{\arceasy}{\texttt{ARC-Easy}\xspace}
\newcommand{\arcchallenge}{\texttt{ARC-Challenge}\xspace}
\newcommand{\lambada}{\texttt{LAMBADA}\xspace}

\newcommand{\TTFT}{\texttt{TTFT}\xspace}
\newcommand{\TPUT}{\texttt{TPUT}\xspace}
\newcommand{\TPOT}{\texttt{TPOT}\xspace}

\newcommand{\DSVL}{\texttt{DS-V2-Lite}\xspace}
\newcommand{\DSMoE}{\texttt{DS-MoE-16B}\xspace}
\newcommand{\QwenThree}{\texttt{Qwen3-30B}\xspace}
\newcommand{\QwenThreeSix}{\texttt{Qwen3.6-35B}\xspace}
\newcommand{\Mixtral}{\texttt{Mixtral}\xspace}

\newcommand{\aOne}{\texttt{A100}\xspace}
\newcommand{\hOne}{\texttt{H100}\xspace}
\newcommand{\aSixT}{\texttt{A6000}\xspace}

\newcommand{\Hone}{\texttt{H1}\xspace}
\newcommand{\Htwo}{\texttt{H2}\xspace}
\newcommand{\Hthree}{\texttt{H3}\xspace}

\newcommand{\afd}{\texttt{AFD}\xspace}

\newcommand{\IB}{\texttt{IB}\xspace}
\newcommand{\RoCE}{\texttt{RoCE}\xspace}
\newcommand{\TCP}{\texttt{TCP}\xspace}

\newcommand{\PPL}{\texttt{PPL}\xspace}

\newcommand{\EP}{\texttt{EP}\xspace}
\newcommand{\TP}{\texttt{TP}\xspace}
\newcommand{\DP}{\texttt{DP}\xspace}
\newcommand{\FFN}{\texttt{FFN}\xspace}
\newcommand{\MoE}{\texttt{MoE}\xspace}
\newcommand{\DBO}{\texttt{DBO}\xspace}

\newcommand{\riptide}{\texttt{Riptide}\xspace}
\newcommand{\fwdEight}{\texttt{Fwd-8}\xspace}
\newcommand{\ripEightEight}{\texttt{Riptide-8/8}\xspace}
\newcommand{\ripSixEight}{\texttt{Riptide-6/8}\xspace}
\newcommand{\ripSixSix}{\texttt{Riptide-6/6}\xspace}

\newcommand{\circnum}[1]{%
  \tikz[baseline=(n.base)]{
    \node[draw=black, fill=white, circle, inner sep=0pt,
          minimum size=1.15em, line width=0.4pt,
          font=\normalfont] (n) {#1};
  }%
}

\papertitlerunning{Tangra: Adaptive Bidirectional Activation Compression for AFD MoE Serving}
\newcommand{\sysname}{\texttt{Tangra}}

\hypersetup{pdftitle={Tangra: Adaptive Bidirectional Activation Compression for Attention--FFN Disaggregated MoE Serving},pdfauthor={Johnson Umeike, Lindsey Song, Shubh Sharma, Bahar Asgari},pdfsubject={Preprint}}
\newcommand{\tightpar}{\tolerance=2500 \looseness=-1\relax}
\newcommand{\yes}{\textcolor{green!50!black}{\ding{51}}}
\newcommand{\no}{\textcolor{red!80!black}{\scalebox{0.8}{\ding{53}}}}
\usepackage{colortbl}
\AtBeginDocument{\abovedisplayskip=8pt minus 1pt \belowdisplayskip=8pt minus 1pt}
\begin{document}
\setlength{\textfloatsep}{24pt minus 2pt}\setlength{\dbltextfloatsep}{20pt minus 4pt}

\twocolumn[
\papertitle{Tangra: Adaptive Bidirectional Activation Compression for Attention--FFN Disaggregated MoE Serving}

\papersetsymbol{equal}{*}

\begin{paperauthorlist}
\paperauthor{Johnson Umeike}{umd}
\paperauthor{Lindsey Song}{umd}
\paperauthor{Shubh Sharma}{umd}
\paperauthor{Bahar Asgari}{umd}
\end{paperauthorlist}

\paperaffiliation{umd}{University of Maryland, College Park, USA}
\papercorrespondingauthor{Johnson Umeike}{jumeike@umd.edu}

\paperkeywords{Mixture-of-Experts, LLM Serving, Attention-FFN Disaggregation,
Activation Compression}

\vskip 0.3in

\begin{abstract}
Attention--FFN disaggregation (\afd{}) serves mixture-of-experts (\MoE{}) models by partitioning attention and feed-forward network (\FFN{}) execution onto separate GPU pools. In every \MoE{} layer, activations traverse the network to the \FFN{} pool, and expert outputs return to the attention pool. Most prior activation-compression schemes either compress only the forward path or enforce a single static precision across an entire deployment. Both approaches forfeit latency savings for two reasons: first, the forward and return directions exhibit asymmetric tolerance to quantization error; second, boundary payload sizes fluctuate by up to 32$\times$ between decode-only steps and mixed steps containing chunked prefill tokens. We present \sysname{}, an \afd{} serving system that dynamically selects boundary precision per direction and per serving step. \sysname{} comprises two components: \riptide{}, a bidirectional boundary codec, and an online, step-bucketed rate controller. \riptide{} independently configures forward and return precisions, fuses attention-side encoding and decoding into existing residual-addition and RMSNorm kernels, and applies an orthogonal Hadamard rotation whose inverse is algebraically folded into the \FFN{} input weights once at load time---enabling per-step precision switching with no measurable overhead and without reloading weights. During serving, the rate controller profiles latency per step bucket, which groups steps of similar type and size, and selects precision pairs that minimize latency within a user-specified quality budget. Across three GPU platforms and two network fabrics, \riptide{} reduces median time per output token (\TPOT{}) by up to 2.2$\times$ and increases output-token throughput by up to 2.03$\times$ relative to BF16, with no statistically significant degradation in end-to-end accuracy in most settings. Compared to DeepEP's forward-only FP8 codec, \riptide{} reduces median \TPOT{} by up to 1.42$\times$ at 8 bits and 1.76$\times$ at 6 bits. On a production conversation trace with \DSMoE{}, the rate controller stays within 4\% of the latency of fixed 6-bit transfers while reducing calibrated quality cost (offline perplexity degradation) by 7.8$\times$. Across three models on \lb{}, the controller at its default budget reduces median \TPOT{} by up to 1.74$\times$ relative to BF16 with a 4.9$\times$ lower calibrated quality cost than fixed 6-bit transfers. \sysname{} is publicly available at \url{https://github.com/CASL-UMD-CS/tangra}.
\end{abstract}

]

\printAffiliationsAndNotice{} 

\section{Introduction}
\label{sec:intro}

{\tightpar{}Mixture-of-experts (MoE) models scale parameter capacity while activating only a sparse subset of feed-forward network (FFN) experts per token~\cite{shazeer2017outrageously,dai2024deepseekmoe}. During autoregressive decoding, attention reads a distinct KV cache per request, whereas experts reuse shared weights across the entire batch and therefore benefit from larger batch sizes. Attention--FFN disaggregation (\afd{}) decouples these compute profiles by placing attention and experts on separate GPU pools, enabling independent provisioning and scaling of each pool~\cite{zhu2025megascaleinfer,stepfun2025step3,zhang2025janus}. However, because activations travel to the FFN pool and outputs return at every MoE layer, inter-pool communication can become a primary bottleneck to \afd{} performance~\cite{liu2026revealing,wu2026howfar}.\par}

\begin{table}[!t]
\centering\footnotesize
\caption{\textit{Comparison of Tangra with prior activation compression and model quantization methods.}}
\label{tab:related}
\setlength{\tabcolsep}{3pt}
\resizebox{\columnwidth}{!}{%
\begin{tabular}{llcccc}
\toprule
Method & Setting & Both & Per-step & Format-invariant & Training- \\
 & & directions & switching & folding & free \\
\midrule
Step-3~\cite{stepfun2025step3} & \afd{} & \no{} & \no{} & \no{} & \yes{} \\
DeepEP~\cite{zhao2025deepep} & EP all-to-all & \no{} & \no{} & \no{} & \yes{} \\
ORION~\cite{umeike2026orion} & \afd{} & \yes{} & \no{} & \no{} & \yes{} \\
EchoMoE~\cite{liu2026echomoe} & EP all-to-all & \yes{} & \no{} & \no{} & \no{} \\
\citet{hansen2024communication} & TP all-gather & -- & \no{} & \no{} & \yes{} \\
Flash Comm.~\cite{li2024flashcomm} & TP all-reduce & -- & \no{} & \no{} & \yes{} \\
TACO~\cite{liu2026taco} & TP all-reduce & -- & \no{} & \no{} & \yes{} \\
QuantPipe~\cite{wang2023quantpipe} & Pipeline & -- & \no{} & \no{} & \yes{} \\
QuaRot~\cite{ashkboos2024quarot} & Model quant. & -- & \no{} & \no{} & \yes{} \\
SpinQuant~\cite{liu2025spinquant} & Model quant. & -- & \no{} & \no{} & \no{} \\
MoEQuant~\cite{hu2025moequant} & Model quant. & -- & \no{} & \no{} & \yes{} \\
EAQuant~\cite{fu2025eaquant} & Model quant. & -- & \no{} & \no{} & \yes{} \\
\midrule
\sysname{} (ours) & \afd{} & \yes{} & \yes{} & \yes{} & \yes{} \\
\bottomrule
\end{tabular}}
\vspace{-2.2em}
\end{table}

\enlargethispage{\baselineskip}%
{\tightpar{}Activation compression mitigates this inter-pool traffic. Step-3 transmits FP8 activations on the forward path and BF16 on the return~\cite{stepfun2025step3}, and DeepEP provides a similar forward-only FP8 option for expert dispatch~\cite{zhao2025deepep}. ORION leverages attention scores to selectively compress tokens~\cite{umeike2026orion}. Recent work also quantizes tensor-parallel collectives~\cite{hansen2024communication,li2024flashcomm,liu2026taco}; however, these collectives operate within a single tightly coupled GPU group, whereas \afd{} traffic flows point-to-point between the attention and FFN pools. Although ORION adapts the fraction of compressed tokens, none of these communication methods selects precision separately for each direction and each step (Table~\ref{tab:related}).\par}

{\tightpar{}We define the network link between the attention and FFN pools as the \emph{\afd{} boundary}. Our empirical characterization reveals why a single static precision is suboptimal. First, the return direction can be several times more sensitive to quantization error than the forward direction, and the more sensitive direction is model-dependent (\S\ref{sec:char:dir}). Second, boundary payload sizes vary sharply across serving steps: decode-only steps generate a single token per active request and emit small payloads, for which roughly half of InfiniBand (\IB{}) transfer latency is fixed per-message overhead that compression cannot remove, whereas mixed steps incorporating chunked prefill tokens emit payloads up to 32$\times$ larger, shifting the bottleneck almost entirely to payload transmission. Consequently, optimal precision depends on both direction and step type. These findings impose three system requirements: compression must benefit both small and large payloads, codec execution latency must remain smaller than the transfer time saved, and selected precisions must respect directional and model-specific error tolerances.\par}

\begin{figure}[t]
\centering
\begin{subfigure}[b]{0.49\columnwidth}
    \centering
    \includegraphics[width=\textwidth]{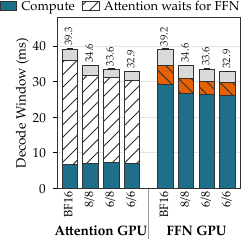}
    \vspace{-1.5em}
    \caption{\Mixtral{}\textit{, \hOne{}, 4A4F-TP}}
    \label{fig:breakdown_mixtral}
\end{subfigure}
\begin{subfigure}[b]{0.49\columnwidth}
    \centering
    \includegraphics[width=\textwidth]{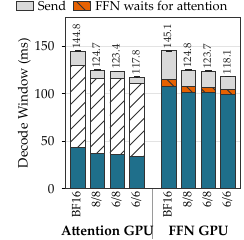}
    \vspace{-1.5em}
    \caption{\texttt{Qwen3}\textit{, \aSixT{}, 2A2F-TP}}
    \label{fig:breakdown_qwen}
\end{subfigure}
\vspace{-1em}
\caption{\textit{Decode-window (single decode-only step) latency breakdown for BF16 and }\riptide{}\textit{ on }\sg{}\textit{ with 256 active requests. Compute includes codec execution and intra-group communication within the attention and \FFN{} pools.}}
\label{fig:intro:breakdown}
\vspace{-1.5em}
\vspace{-4pt}
\end{figure}

{\tightpar{}As summarized in Table~\ref{tab:related}, prior methods fail to meet these requirements for four reasons. First, existing \afd{} and expert-parallel codecs compress only the forward path, apply symmetric formats, or rely on trained codecs, offering no training-free mechanism to decouple directional precision based on measured tolerance. Second, standalone encode/decode kernels introduce extra kernel launches and global-memory round trips, which can cause codec overhead to exceed communication savings for small payloads or fast interconnects~\cite{hansen2024communication,bian2024compressing}. Third, rotation-based quantization disperses activation outliers and folds the inverse rotation into the model weights~\cite{ashkboos2024quarot,liu2025spinquant}, and EAQuant folds per-channel scales into the router and expert weights~\cite{fu2025eaquant}. In both cases, the folded weights accept only transformed inputs; a system that switches between compressed and native BF16 messages would therefore need to maintain a second, unfolded copy of the weights. Fourth, prior schemes fix precision per deployment or adapt it only when network bandwidth changes~\cite{wang2023quantpipe}, ignoring per-step payload variation.\par}

We present \sysname{}, an \afd{} serving system that adapts boundary precision per direction and per serving step. \sysname{} introduces four core techniques:
\begin{itemize}
    \vspace{-0.8em}
    \item \textbf{Direction-decoupled precision.} Forward and return paths operate at independent precisions, preserving higher precision on the more sensitive direction (\S\ref{sec:design:codec:format}).
    \vspace{-0.6em}
    \item \textbf{Norm-fused boundary codec.} Attention-side encoding and decoding execute directly within the model's existing residual-addition and RMSNorm kernel, eliminating extra kernel launches and global-memory passes on the attention side (\S\ref{sec:design:codec:execution}).
    \vspace{-0.6em}
    \item \textbf{Format-invariant folding.} All precisions, including BF16, transmit the same rotated representation, with the inverse rotation folded once into the router and expert input weights. A single set of weights serves every precision, enabling seamless per-step switching without modifying weights, buffers, or captured CUDA graphs (\S\ref{sec:design:codec:modes}).\vspace{-0.6em}
    \item \textbf{Step-bucketed rate control.} Given a \emph{mode} (a forward/return precision pair), an online controller profiles mode latencies per step bucket during serving and selects modes that minimize latency within a user-specified quality budget (\S\ref{sec:design:controller}).
\end{itemize}
\vspace{-0.6em}
{\tightpar{}\sysname{}'s codec, \riptide{}, implements the first three techniques. Figure~\ref{fig:intro:breakdown} shows that \riptide{} reduces decode-only step latency relative to BF16 by up to 1.19$\times$ for \Mixtral{} on \hOne{} GPUs and 1.23$\times$ for \texttt{Qwen3-30B-A3B} on \aSixT{} GPUs (deployment layouts such as 4A4F-TP and 2A2F-TP are defined in \S\ref{sec:char}).\par}

In summary, this paper makes the following contributions:
\vspace{-1.2em}
\begin{itemize}
    \item A characterization of \afd{} boundary traffic across workloads, parallelism layouts, and network fabrics, demonstrating that payload sizes span orders of magnitude and that quantization sensitivity is directional and model-dependent (\S\ref{sec:char}).
    \vspace{-0.6em}
    \item \riptide{}, a bidirectional boundary codec featuring direction-decoupled precision, norm-kernel fusion on the attention side, and format-invariant weight folding for low-overhead runtime switching (\S\ref{sec:design:codec}).
    \vspace{-0.6em}
    \item Step-bucketed rate control, which profiles mode latencies online and selects precision pairs under a user-specified quality budget (\S\ref{sec:design:controller}).
    \vspace{-0.6em}
    \item A comprehensive evaluation across three GPU platforms and two network fabrics, spanning forward-only baselines, end-to-end task accuracy, dynamic load adaptation, and codec overhead (\S\ref{sec:eval}).
\end{itemize}

\vspace{-0.7em}

{\tightpar{}Across evaluated deployments, \riptide{} reduces median \TPOT{} by up to 2.2$\times$ relative to BF16 and 1.7$\times$ relative to forward-only compression (\Mixtral{} with 2,048 concurrent \sg{} users), while increasing output-token throughput by up to 2.03$\times$ over BF16 (\Mixtral{} with 384 concurrent \lb{} users). Most end-to-end accuracy comparisons exhibit no statistically significant loss, and offline perplexity rises by at most 1.16\% under 6-bit bidirectional transfers. On the Azure conversation trace~\cite{patel2024splitwise} with \DSMoE{}, the rate controller remains within 4\% of fixed 6-bit latency with a 7.8$\times$ lower calibrated quality cost.\par}

\vspace{-0.5em}
\section{Background}
\label{sec:background}

\subsection{Disaggregated MoE Serving}
\label{sec:bg:afd}
\begin{figure}[t]
\centering
\begin{subfigure}[b]{0.61\columnwidth}
    \centering
    \includegraphics[width=\linewidth]{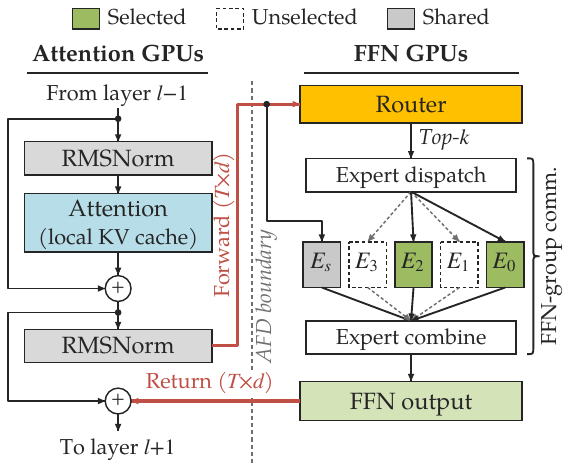}
    \vspace{-1.5em}
    \caption{\textit{\afd{} execution}}
    \label{fig:afd_execution}
\end{subfigure}
\hspace{0.2em}
\begin{subfigure}[b]{0.35\columnwidth}
    \centering
    \includegraphics[width=\linewidth]{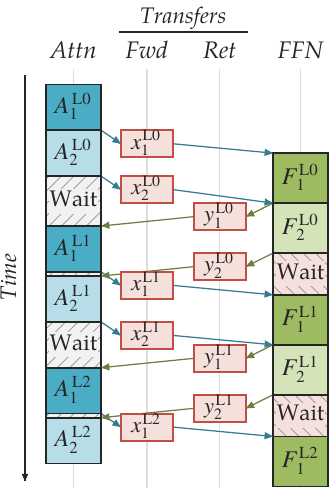}
    \vspace{-1.5em}
    \caption{\textit{Dual batch overlap}}
    \label{fig:dbo}
\end{subfigure}
\vspace{-0.9em}
\caption{\textit{Execution flow in disaggregated MoE serving. (a) Per-layer execution. (b) \DBO{} timeline. $A_i^{L_j}$ and $F_i^{L_j}$ denote attention and \FFN{} computation for micro-batch $i$ in layer $j$. $x$/$y$ denote forward/return transfers. Hatched regions indicate GPU idle time.}}
\label{fig:background}
\vspace{-1.7em}
\end{figure}

\vspace{-0.5em}
In each \MoE{} layer, a router assigns each token to its top-$k$ \FFN{} experts, whose outputs are weighted and summed~\cite{shazeer2017outrageously}. Shared experts, when present, process every token~\cite{dai2024deepseekmoe}. \afd{} partitions attention and \FFN{} computation onto independently provisioned GPU groups~\cite{zhu2025megascaleinfer,stepfun2025step3,zhang2025janus}. Attention GPUs retain the KV cache and forward activations to the \FFN{} GPUs, whose combined outputs return for residual addition before the next layer. In our deployments, illustrated in Figure~\ref{fig:background}(a), the router also runs on the \FFN{} side, so attention GPUs forward normalized activations for both routing and expert computation. In both directions, the boundary tensor has shape $T\times d$, where $T$ denotes the number of token rows and $d$ the hidden dimension.

\textbf{Parallelism.} On the attention side, tensor parallelism (\TP{}) shards attention projections across GPUs, whereas data parallelism (\DP{}) replicates them across independent request batches. On the \FFN{} side, \TP{} partitions individual experts across GPUs, whereas expert parallelism (\EP{}) places whole experts on distinct GPUs. Deployments may adopt \TP{}-only, \EP{}-only, or hybrid \TP{}+\EP{}~\cite{stepfun2025step3}, which assigns experts to GPU subgroups and shards each expert within its subgroup. Depending on the layout, intra-group \FFN{} communication either routes tokens to their selected experts or reduces partial outputs across GPUs.

\vspace{-0.5em}
\subsection{Inference Scheduling}
\label{sec:bg:scheduling}
\vspace{-0.5em}
Each serving step executes a forward pass over a scheduler-selected batch, determining the token payload crossing the \afd{} boundary. Prefill processes prompt tokens, whereas decode generates one token per active request. Chunked prefill splits prompts into smaller chunks that batch alongside ongoing decode tokens~\cite{agrawal2024sarathi}. We term steps containing only decode tokens \emph{decode-only}, and classify all steps containing prefill tokens, including prefill-only steps, as \emph{mixed}. Boundary transfer volume therefore scales with the combined prefill and decode token count in the step.

To overlap boundary communication with computation, \afd{} systems split scheduled batches into micro-batches~\cite{zhu2025megascaleinfer,stepfun2025step3}. Dual batch overlap (\DBO{}) employs two micro-batches so one communicates while the other computes~\cite{zhao2025insights,vllmdbo}. Figure~\ref{fig:background}(b) illustrates both micro-batches across layers, highlighting attention-side stalls awaiting \FFN{} outputs and \FFN{}-side stalls awaiting incoming activations.

\vspace{-0.5em}
\subsection{Activation Quantization}
\label{sec:bg:quantization}
\vspace{-0.5em}

Activation compression reduces inter-GPU traffic but yields net latency savings only when communication reductions exceed codec overhead~\cite{hansen2024communication}. Activations lack the strong low-rank structure of gradients, limiting the applicability of low-rank gradient compression~\cite{bian2024compressing}. Uniform per-token quantization instead maps activations onto evenly spaced levels using a single scale factor per token. Lower bit widths shrink payload size but widen quantization spacing, increasing potential reconstruction error. Activation outliers disproportionately expand the dynamic range and degrade resolution for smaller values. Applying a Hadamard rotation multiplies each activation vector by a fixed orthogonal matrix, dispersing outliers across dimensions and improving quantization accuracy~\cite{ashkboos2024quarot,liu2025spinquant}.

\vspace{-1em}
\section{Characterizing \afd{} Traffic} 
\label{sec:char}
\vspace{-0.5em}

This section characterizes inter-pool traffic in \afd{} and quantifies its contribution to serving latency.

\textbf{Models and Workloads.} We serve five \MoE{} models using vLLM and its \afd{} plugin~\cite{kwon2023vllm,vllm2026afd}: DeepSeek-V2-Lite (\DSVL{}), DeepSeek-MoE-16B (\DSMoE{}), Qwen3-30B-A3B (\QwenThree{}), and Qwen3.6-35B-A3B (\QwenThreeSix{}), all with hidden size 2048, alongside Mixtral-8$\times$7B (\Mixtral{}) with hidden size 4096. Serving workloads comprise ShareGPT (\SG{})~\cite{sharegpt} and LongBench (\LB{})~\cite{bai2024longbench}, while quality evaluation additionally uses WikiText (\WT{})~\cite{merity2017pointer} and \gsm{}~\cite{cobbe2021gsm8k}.

\begin{figure}[t]
\centering
\begin{subfigure}[b]{0.48\columnwidth}
    \centering
    \vspace{0.3em}
    \includegraphics[width=\textwidth]{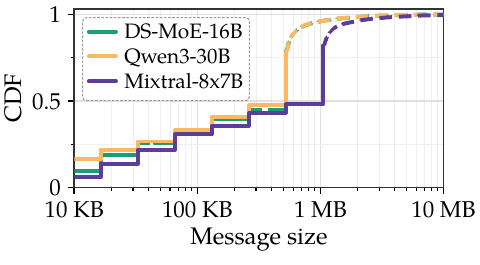}
    \vspace{-1.8em}
    \caption{\textit{ShareGPT, $c{=}512$}}
    \label{fig:bytes_sg}
\end{subfigure}
\begin{subfigure}[b]{0.48\columnwidth}
    \centering
    \includegraphics[width=\textwidth]{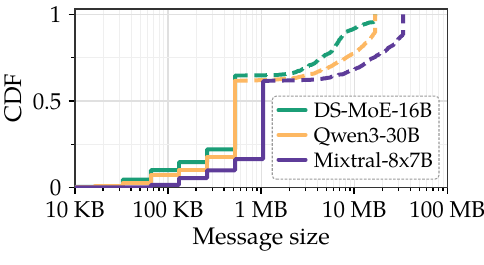}
    \vspace{-1.8em}
    \caption{\textit{LongBench, $c{=}224$}}
    \label{fig:bytes_lb}
\end{subfigure}
\begin{subfigure}[b]{0.48\columnwidth}
    \centering
    \includegraphics[width=\textwidth]{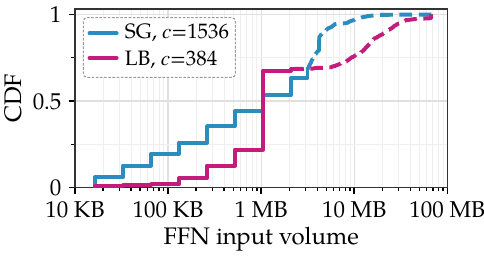}
    \vspace{-1.8em}
    \caption{\textit{DS-MoE-16B, 4A1F-DP}}
    \label{fig:bytes_4a1f}
\end{subfigure}
\begin{subfigure}[b]{0.48\columnwidth}
    \centering
    \includegraphics[width=\textwidth]{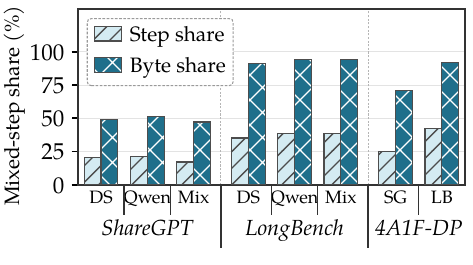}
    \vspace{-1.8em}
    \caption{\textit{Mixed-step contributions}}
    \label{fig:bytes_share}
\end{subfigure}
\vspace{-0.8em}
\caption{\textit{BF16 boundary traffic on \hOne{}. (a)--(c) CDFs per micro-batch at $c$ active requests. (a), (b) Rank-to-rank payload sizes in 2A2F-TP }(\DSMoE{}, \QwenThree{})\textit{ and 4A4F-TP }(\Mixtral{})\textit{. (c) Aggregate FFN input. Solid/dashed curves denote decode-only/mixed steps. (d) Mixed-step fraction of total steps and bytes for 2A2F-TP (left) and 4A1F-DP with }\DSMoE{}\textit{ (right).}}
\label{fig:bytes}
\vspace{-1.5em}
\end{figure}

\textbf{Deployment Configuration.} We denote $m$ attention and $n$ \FFN{} GPUs by $m$A$n$F-TP/DP, where the suffix specifies attention parallelism (e.g., 4A1F-DP connects four attention replicas to one \FFN{} GPU). Routed experts use \EP{}-only, combining outputs on the \FFN{} side before returning them to attention GPUs. At each \MoE{} layer, a token's hidden state crosses the boundary in both directions, occupying $2d$ bytes per direction in BF16 (4096 bytes for the first four models and 8192 bytes for \Mixtral{}). Experiments span \aOne{} and \hOne{} deployments over \IB{} and \aSixT{} deployments over RDMA over Converged Ethernet (\RoCE{}), detailed in \S\ref{sec:method}.

Below, we quantify boundary transfer volume in \S\ref{sec:char:bytes}, GPU stall time in \S\ref{sec:char:time}, reducible transfer latency in \S\ref{sec:char:link}, and directional quantization tolerance in \S\ref{sec:char:dir}.
\vspace{-0.5em}
\subsection{Boundary Transfer Volume}
\label{sec:char:bytes}
\vspace{-0.5em}

Payload sizes vary substantially with workload and layout. Figures~\ref{fig:bytes}(a) and~\ref{fig:bytes}(b) plot per-micro-batch BF16 message sizes exchanged between one attention GPU and one \FFN{} GPU on \hOne{}. Decode-only messages reach 0.5\,MiB for \DSMoE{} and \QwenThree{} and 1\,MiB for \Mixtral{}, whereas mixed steps containing prefill chunks reach 16\,MiB and 32\,MiB, respectively, on \LB{}. When multiple attention replicas share an \FFN{} GPU, it aggregates traffic from all replicas. Under 4A1F-DP, the \FFN{} GPU receives up to 72\,MiB per micro-batch in mixed steps, as shown in Figure~\ref{fig:bytes}(c).

Figure~\ref{fig:bytes}(d) shows that mixed steps contribute disproportionately to total traffic. They account for 17--21\% of steps yet carry roughly half of transferred bytes on \SG{}, rising to 35--39\% of steps and 91--94\% of bytes on \LB{}. Under 4A1F-DP on \SG{}, mixed steps represent roughly 25\% of steps and 71\% of bytes.

\observation{1}{Boundary payload sizes span orders of magnitude, with mixed steps representing a minority of steps yet carrying roughly half or more of total transferred bytes.}

\begin{figure}[t]
\centering
\begin{subfigure}[b]{0.49\columnwidth}
    \centering
    \includegraphics[width=\textwidth]{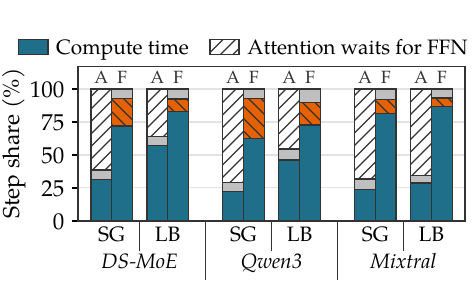}
    \vspace{-2em}
    \caption{\textit{\aOne{}}}
    \label{fig:time_a100}
\end{subfigure}
\begin{subfigure}[b]{0.49\columnwidth}
    \centering
    \includegraphics[width=\textwidth]{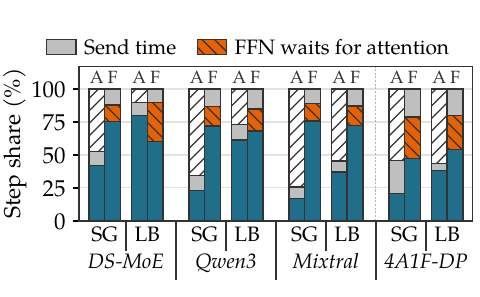}
    \vspace{-2em}
    \caption{\textit{\hOne{}}}
    \label{fig:time_h100}
\end{subfigure}
\vspace{-1em}
\caption{\textit{BF16 decode step breakdown on attention (A) and FFN (F) GPUs at maximum served concurrency. Layouts are 2A2F-TP }(\DSMoE{}, \QwenThree{})\textit{, 4A4F-TP }(\Mixtral{})\textit{, and 4A1F-DP (\DSMoE{}) for the two rightmost A/F pairs on \hOne{}{}.}}
\label{fig:time}
\vspace{-1.5em}
\vspace{-4pt}
\end{figure}

\vspace{-0.5em}
\subsection{Decode Step Latency Breakdown}
\label{sec:char:time}
\vspace{-0.5em}
To evaluate whether computation hides boundary communication, we profile BF16 decode steps on \aOne{} and \hOne{} GPUs in Figure~\ref{fig:time}. Here and in Figure~\ref{fig:intro:breakdown}, overlapping activities on an attention GPU are counted once, attributing time to compute if active, else to send if active, and otherwise to receive/wait. Attention GPUs spend 47--74\% of step time awaiting \FFN{} results on \SG{} and 10--65\% on \LB{}. Because this wait conflates network transfer with expert execution, we also measure how long \FFN{} GPUs remain idle awaiting incoming activations.

Even under \DBO{}, \FFN{} GPUs experience non-trivial stalls awaiting activations. As Figures~\ref{fig:time}(a) and~\ref{fig:time}(b) show, these waits consume up to 30\% of step time for \QwenThree{} on \aOne{} and 26--31\% for \DSMoE{} under 4A1F-DP on \hOne{}, extending decode steps beyond expert execution alone.
\observation{2}{Overlapping communication with computation across micro-batches does not always hide \afd{} communication. \FFN{} GPUs can still stall awaiting activations from attention GPUs.}

\vspace{-0.5em}
\subsection{Transfer Regimes for Activation Compression}
\label{sec:char:link}
\vspace{-0.5em}

\begin{figure}[b]
\centering
\vspace{-1em}
\begin{subfigure}[b]{0.48\columnwidth}
    \centering
    \includegraphics[width=\textwidth]{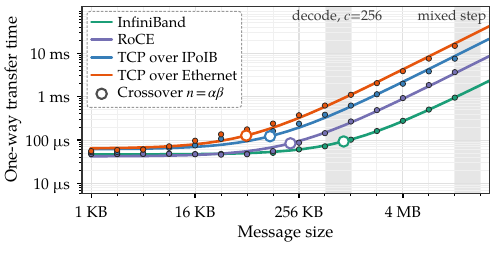}
    \vspace{-1.8em}
    \caption{\textit{Transfer time}}
    \label{fig:link_time}
\end{subfigure}
\hfill
\begin{subfigure}[b]{0.48\columnwidth}
    \centering
    \includegraphics[width=\textwidth]{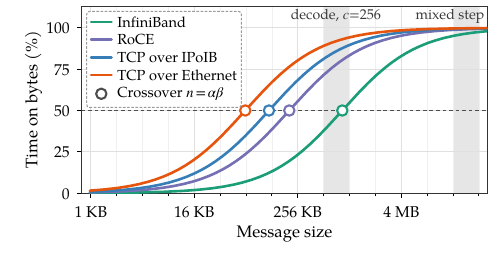}
    \vspace{-1.8em}
    \caption{\textit{Payload time share}}
    \label{fig:link_share}
\end{subfigure}
\vspace{-1em}
\caption{\textit{One-way inter-node NCCL transfers. Circles mark the crossover where fixed overhead equals payload transmission time. Shaded bands denote decode-only and mixed-step payload sizes.}}
\label{fig:link}
\end{figure}

Every message incurs both a fixed overhead independent of size and a transmission cost scaling with payload bytes. Compression reduces only the latter. Figure~\ref{fig:link}(a) separates these components using one-way inter-node NCCL measurements fitted to the Hockney model~\cite{hockney1994communication}, $t=\alpha+n/\beta$, where $\alpha$ is the fixed per-message overhead, $n$ is the payload size, and $\beta$ is the effective bandwidth. Fit error stays within 6\% on \IB{} and 30\% on \RoCE{} and \TCP{}. Both costs equalize at the \emph{crossover size} $n=\alpha\beta$, marked by circles in the figure and listed in Table~\ref{tab:link}. Above the crossover size, payload transmission dominates fixed overhead.

\begin{table}[t]
\centering\footnotesize
\caption{\textit{Transfer model parameters and crossover sizes.}}
\label{tab:link}
\setlength{\tabcolsep}{4pt}
\begin{tabular}{lrrr}
\toprule
Network fabric & $\alpha$ ($\mu$s) & $\beta$ (GB/s) & $\alpha\beta$ (KiB) \\
\midrule
InfiniBand (HDR 200\,Gb/s) & 46.5 & 18.5 & 843 \\
\RoCE{} (2$\times$100\,GbE) & 42.2 & 4.95 & 204 \\
\TCP{} over IPoIB (200\,Gb/s) & 61.3 & 1.97 & 118 \\
\TCP{} over Ethernet (10\,GbE) & 63.7 & 1.01 & 63 \\
\bottomrule
\end{tabular}
\vspace{-1.5em}
\end{table}

Figure~\ref{fig:link}(b) plots the payload share of fitted transfer time, $n/(\alpha\beta+n)$, which upper-bounds the fraction removable by compression. For 0.5--1\,MiB decode messages, this share is 38--55\% on \IB{}, 72--83\% on \RoCE{}, 81--90\% on \TCP{} over IPoIB, and 89--94\% on \TCP{} over Ethernet. For 16--32\,MiB mixed-step messages, predicted shares exceed 95\% across all fabrics. Compression therefore offers greater fractional savings in mixed steps, though net gains still depend on compression ratio and codec time. On \IB{}, 0.5--1\,MiB decode-only messages sit near the 843\,KiB crossover, leaving roughly half of transfer latency fixed and unremovable, whereas mixed-step messages exceed the crossover by 19--39$\times$. On \RoCE{}, both step types lie above the 204\,KiB crossover. A precision that benefits mixed steps may therefore not pay off on decode-only steps within the same run, which motivates selecting precision per step rather than per deployment.

\observation{3}{Payload size and network characteristics bound the transfer time removable by compression. On \IB{}, roughly half of decode-only transfer latency is fixed overhead, whereas mixed-step transfer latency is dominated by payload bytes, shifting compression's benefit from step to step.}

\vspace{-0.5em}
\subsection{\afd{} Boundary Tolerance to Quantization}
\label{sec:char:dir}
\vspace{-0.5em}
We next evaluate quantization-error tolerance across the \afd{} boundary. First, we quantize one direction at 4, 6, or 8 bits after Hadamard rotation while keeping the other in BF16. Second, we quantize both directions at 4--8 bits with and without rotation. Third, we test whether preserving a small subset of tokens in BF16 improves quality at 4 and 6 bits. All experiments apply uniform per-token quantization, with rotated variants adopting the format of \riptide{}, which applies a Hadamard rotation prior to quantization. To isolate quantization error from transfer and kernel effects, we measure quality offline on \hOne{} GPUs by encoding boundary activations at the target bit width and reconstructing them in BF16 before downstream computation. Each configuration evaluates the same 96 texts from \WT{}, \SG{}, and \gsm{} (64--512 tokens each under the model's tokenizer) with 95\% confidence intervals (\texttt{CI}).

\begin{figure}[t]
\centering
\includegraphics[width=\columnwidth]{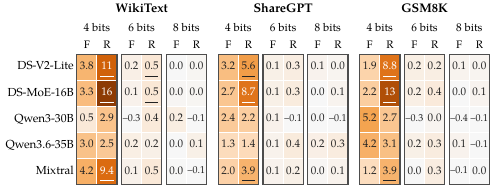}
\vspace{-2.5em}
\caption{\textit{Percent change in perplexity (\PPL{}) relative to BF16 under single-direction quantization (forward F or return R). Underlines indicate cases where return quantization degrades \PPL{} significantly more than forward (nonoverlapping 95\% \texttt{CI}).}}
\label{fig:dir}
\vspace{-1.5em}
\end{figure}

\textbf{Directional Sensitivity.} Figure~\ref{fig:dir} compares forward and return quantization. At 4 bits, the perplexity increase from return quantization is 1.75--5.92$\times$ that of forward quantization on \DSVL{}, \DSMoE{}, and \Mixtral{}, with nonoverlapping confidence intervals across all three datasets. By contrast, intervals overlap for \QwenThree{} and \QwenThreeSix{}, and the more sensitive direction varies by dataset. At 6 bits, return quantization still incurs a larger perplexity increase than forward quantization on the DeepSeek models and \Mixtral{}, though all single-direction increases stay below 0.6\%. At 8 bits, all changes fall within 0.5\% in magnitude, and intervals span zero except on \sg{} for \DSVL{} forward, \DSMoE{} return, and \Mixtral{} return (which rises by 0.086\%).
\observation{4}{Equal payload sizes do not imply equal quantization tolerance. The return path can be more sensitive than the forward path, with asymmetry depending on the model.}

\begin{figure}[t]
\centering
\includegraphics[width=\columnwidth]{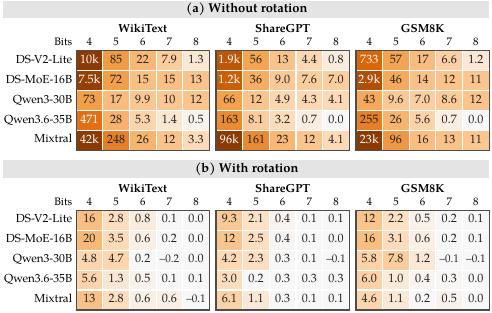}
\vspace{-2.5em}
\caption{\textit{Percent change in perplexity (\PPL{}) relative to BF16 under bidirectional quantization (a) without and (b) with Hadamard rotation, sharing a logarithmic color scale (\textnormal{k} $= 10^3$).}}
\label{fig:bits}
\vspace{-1.5em}
\end{figure}

{\tightpar{}\textbf{Effect of Rotation.} Because each token is quantized twice per layer across an \afd{} boundary, once per direction, we evaluate bidirectional quantization in Figure~\ref{fig:bits} to determine which bit widths the boundary tolerates. At 6 bits, rotation lowers the \PPL{} increase from 3.23--25.52\% to 0.17--1.16\% across models and datasets. At 8 bits, rotated changes span $-0.09$\% to $+0.30$\%. Even with rotation, 4-bit quantization inflates \PPL{} by 2.96--20.45\%. We therefore retain rotated bit widths of 6 and 8 as candidate precisions and exclude 4 bits.\par}
\observation{5}{With rotation, 6- and 8-bit bidirectional quantization increases \PPL{} by at most roughly 1\%, whereas 4-bit quantization increases \PPL{} by about 3\% or more. Tolerable precision depends on the model and workload.}

\begin{figure}[b]
\vspace{-1.5em}
\centering
\includegraphics[width=\columnwidth]{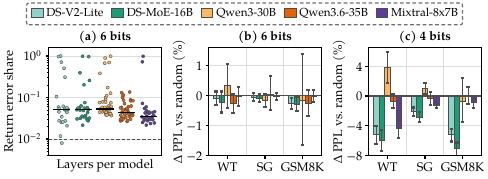}
\vspace{-2.5em}
\caption{\textit{Selective token protection. (a) Per-layer massive-activation (}\texttt{MA}\textit{) return-error share at 6 bits, averaged across datasets. Black bars denote medians, while the dashed line denotes 1\%. (b), (c) \PPL{} change when keeping }\texttt{MA}\textit{ instead of random tokens in BF16 in both directions. Negative values favor }\texttt{MA}\textit{ protection. Error bars show paired 95\% \texttt{CI}s.}}
\label{fig:ma}
\end{figure}

\textbf{Selective Token Protection.} We next test whether preserving selected tokens improves quality over uniform quantization. Motivated by ORION~\cite{umeike2026orion} and studies of massive activations (\texttt{MA}) and pivot tokens~\cite{sun2024massive,liu-etal-2024-intactkv}, we select the top 1\% of tokens per layer and text by $\|y\|_2^2/\|h\|_2^2$, where $y$ is the \FFN{} output and $h$ is the residual. Figure~\ref{fig:ma}(a) shows that these \texttt{MA} tokens represent a large share of return-path quantization error in some layers. Yet keeping them in BF16 in both directions yields limited benefit at 6 bits, as shown in Figure~\ref{fig:ma}(b). At 4 bits, Figure~\ref{fig:ma}(c) shows that protection lowers perplexity for both DeepSeek models and \Mixtral{} across datasets, yet degrades it for \QwenThree{} on \WT{} and \SG{}. Concentrated error therefore does not imply that protecting a token improves quality, consistent with model-dependent responses to \texttt{MA} interventions~\cite{owen2025refined}.

Because the router receives quantized forward activations, quantization error can also perturb expert selections, though prior work attributes only part of quantization quality loss to such routing flips~\cite{sakthivel2026launchbound,gu2026detecting}. In Appendix~\ref{sec:appendix:routing}, 6-bit forward quantization leaves expert selections unchanged for 85--91\% of tokens on average across layers and datasets on DeepSeek and Qwen models, and 98\% on \Mixtral{}, raising \PPL{} by under 0.2\%.
\observation{6}{The benefit of protecting tokens with concentrated quantization error depends on the model and precision.}

\vspace{-0.5em}
\section{Tangra Design}
\label{sec:design}

\begin{figure*}[t]
\centering
\includegraphics[width=\textwidth]{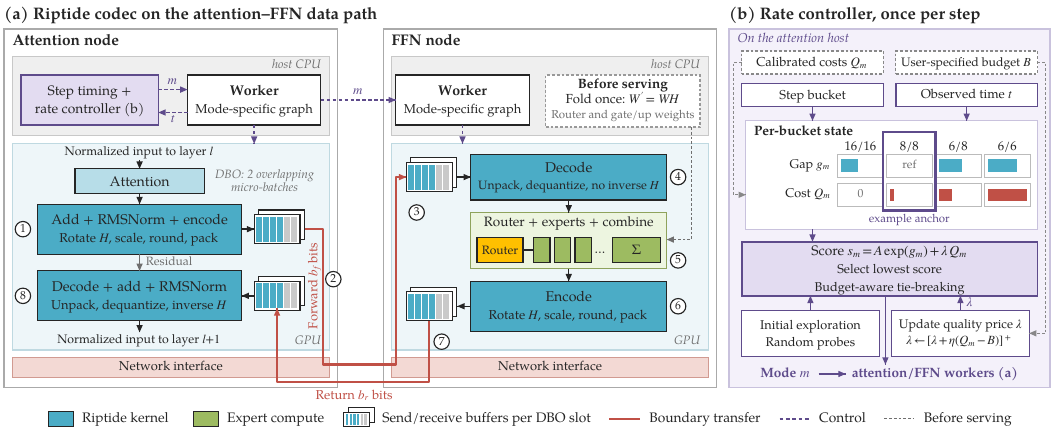}
\vspace{-2em}
\caption{\textit{Tangra overview. (a) Numbered codec execution sequence. Attention-side encoding and decoding are fused with residual addition and RMSNorm, while FFN-side encoding and decoding use standalone kernels. (b) Per-step mode selection shared across all layers and both micro-batches. Latency gaps are learned per bucket, while calibrated costs are shared. Bars and the example anchor are schematic. 16/16 denotes rotated BF16. Decode steps replay mode-specific CUDA graphs.}} 
\label{fig:overview}
\vspace{-1.2em}
\end{figure*}

\vspace{-0.2em}
\subsection{System Overview}
\label{sec:design:overview}
\vspace{-0.5em}
\sysname{} comprises two components, shown in Figure~\ref{fig:overview}: \riptide{}, which compresses activations bidirectionally, and a rate controller, which selects per-step precision. Each design choice stems directly from \S\ref{sec:char}. Because directional error tolerances differ (Observation~4), \sysname{} configures forward and return precisions independently. Because compression benefits vary across steps (Observations~1--3), \sysname{} switches precision between steps using a shared rotated representation with no measurable overhead. To prevent codec overhead from negating transfer savings, \sysname{} reduces extra kernels and memory passes via weight folding and an attention-side codec fused into an existing kernel.

\riptide{} (\S\ref{sec:design:codec}) applies a Hadamard rotation~\cite{ashkboos2024quarot,liu2025spinquant} to boundary activations and exposes four forward/return precision pairs, $\{16/16,8/8,6/8,6/6\}$, spanning distinct latency--quality tradeoffs. Because all pairs, including rotated BF16 at 16/16, share the same rotated representation, precision can vary without modifying folded weights. On the attention side, encoding and decoding execute within the model's existing residual-addition and RMSNorm kernel.

The rate controller (\S\ref{sec:design:controller}) selects one mode per serving step, applied uniformly across all layers and both \DBO{} micro-batches. Guided by observed step latencies and calibrated per-mode quality costs, it adapts compression within a user-specified average cost budget. Control metadata propagates the selected mode to attention and \FFN{} workers so both sides agree on the forward and return precisions.

\vspace{-0.5em}
\subsection{Bidirectional Codec}
\label{sec:design:codec}
\vspace{-0.5em}
Unlike prior methods in Table~\ref{tab:related}, \riptide{} makes precision a runtime choice per step and direction by maintaining one rotated representation and one set of folded \FFN{} weights across all precisions. Its boundary execution targets two overheads that can offset communication savings: (1) extra kernel launches and (2) repeated activation memory accesses. Figure~\ref{fig:overview}(a) traces the execution sequence.

\vspace{-0.5em}
\subsubsection{Rotated Payload Format}
\label{sec:design:codec:format}
\vspace{-0.5em}
The directional sensitivity in \S\ref{sec:char:dir} motivates \emph{direction-decoupled precision}, as compressing only the forward path leaves half of boundary bytes in BF16, while symmetric compression ignores asymmetric tolerances. Let $b_f$ and $b_r$ denote forward and return bit widths, respectively. Within each direction, \riptide{} performs uniform per-token quantization and does not preserve selected tokens at higher precision, since those gains were model- and precision-dependent in \S\ref{sec:char:dir}.

For a token activation $x\in\mathbb{R}^{d}$, the encoder applies a normalized Hadamard matrix $H$ satisfying $H^\top H=I$, dispersing outliers across dimensions to reduce their impact on quantization scale. To keep rotation overhead low, \riptide{} computes $r=Hx$ via two stages of Tensor-Core matrix multiplication~\cite{agarwal2024hadacore} inside its Triton kernels, then quantizes at bit width $b\in\{6,8\}$:
\vspace{-0.5em}
\begin{equation}
\begin{aligned}
s &= \frac{\max(\|r\|_\infty,\epsilon)}{2^{b-1}-1},\\
q &= \operatorname{clip}\!\left(
\operatorname{round}(r/s),-2^{b-1},2^{b-1}-1
\right).
\end{aligned}
\label{eq:codec:quant}
\vspace{-0.5em}
\end{equation}
where $\epsilon$ prevents a zero scale. The receiver reconstructs $\hat{r}=sq$ as an approximation to $r=Hx$. Our implementation uses a fixed transform across all $d$ dimensions without random signs. For $b\in\{6,8\}$, each token stores packed quantized integers plus one FP32 scale $s$ (one byte per value at 8 bits, or separate 4-bit and 2-bit fields at 6 bits). For $T$ token rows of hidden size $d$, including padding rows matching a captured CUDA graph batch size, each payload occupies $T(db/8+4)$ bytes: $db/8$ bytes of quantized values and four scale bytes per row.

\vspace{-0.5em}
\subsubsection{Boundary Execution}
\label{sec:design:codec:execution}
\vspace{-0.5em}
\textbf{Forward path.} At \circnum{1} in Figure~\ref{fig:overview}(a), the attention GPU fuses residual addition, RMSNorm, rotation, quantization, and packing into a single kernel that writes the encoded payload directly to the send buffer. This \emph{norm-fused boundary codec} avoids writing a normalized BF16 tensor to global memory and reading it back in a separate encoder. Its runtime therefore encompasses the model's existing operations and the send-buffer write alongside rotation and quantization. NCCL point-to-point communication transfers the packed values and scales to the \FFN{} GPU (\circnum{2}--\circnum{3}).

At \circnum{4}, the \FFN{} GPU reconstructs $\hat{r}=sq$ in the rotated basis. To avoid applying an inverse transform $H^\top\hat{r}$ before routing and expert computation, \riptide{} folds the inverse transform into the input-projection weights~\cite{ashkboos2024slicegpt,ashkboos2024quarot}. Because the normalized Hadamard transform is symmetric in our implementation ($H^\top=H=H^{-1}$), each weight matrix $W$ becomes
\vspace{-0.5em}
\begin{equation}
W'=WH,
\qquad
W'(Hx)=Wx.
\label{eq:codec:fold}
\vspace{-0.5em}
\end{equation}
Weight folding runs once at model loading for the router, routed and shared expert gate/up projections, and the shared-expert gate in \QwenThreeSix{}. The folded weights are computed in FP32 to limit rounding error and then stored in BF16. Dense \FFN{} input projections, including the initial layers of \DSVL{} and \DSMoE{}, are folded identically, while attention weights and \FFN{} output projections remain unchanged. Because \riptide{} rotates activations at every precision, including 16/16, one copy of $W'$ serves all four modes (\S\ref{sec:design:codec:modes}).

The router and experts then execute normally at \circnum{5}.

\textbf{Return path.}
At \circnum{6}, a standalone kernel applies the same rotation, quantization, and packing procedure to the completed \FFN{} output $y$. It runs only after all routed and shared expert outputs are summed, including any reduction across \FFN{} GPUs, encoding the final \FFN{} output.

Following the transfer at \circnum{7}, step \circnum{8} reconstructs $\hat{y}=H^\top(s_rq_r)$, where $s_r$ and $q_r$ denote the return-path scale and quantized integers. The inverse rotation fuses with residual addition and the next layer's RMSNorm, avoiding a separate global-memory write for the reconstructed \FFN{} output. The first layer's initial normalization and the final return decode execute separately because they lack a preceding return or subsequent attention layer, respectively.

\vspace{-0.5em}
\subsubsection{Precision Switching at Runtime}
\label{sec:design:codec:modes}
\vspace{-0.5em}
Runtime precision switching, enabled by \emph{format-invariant folding}, distinguishes \riptide{} from static rotated codecs. This mechanism allows the rate controller to change forward and return precisions between steps while weights and buffers remain unchanged. Because folded weights accept only rotated inputs, the 16/16 mode transmits rotated BF16 values rather than native BF16. Transmitting native BF16 would require storing a second, unfolded copy of these weights. Appendix~\ref{sec:appendix:codec_timing} quantifies this overhead. In 16/16 mode, the scale field is fixed to $s=1$, leaving transmitted values unscaled.

\enlargethispage{\baselineskip}Workers preallocate send/receive buffers per peer, direction, and \DBO{} micro-batch slot, sized for the widest selectable format. Although this reserves more memory than lower-precision modes use, buffers never require reallocation or movement across mode switches, and lower-precision modes transmit only the filled portion of each buffer. Because a CUDA graph is captured beforehand for each mode and supported token count, switching precision simply selects a different graph. Applying a single mode per serving step ensures attention and \FFN{} GPUs maintain matching payload formats.

\begin{algorithm}[t]
\caption{Per-step rate control}
\label{alg:controller}
\footnotesize
\begin{algorithmic}[1]
\Require Mode costs $Q_m$, budget $B$, price $\lambda=0$
\For{each serving step}
    \algphase{Update from completed steps}
    \For{each delivered observation $(u,m,t)$}
        \State Update the recent calibrated-cost average
        \State Update bucket $u$'s latency estimates
        \State Restart gap exploration if change is detected
        \State $\lambda\gets\max(0,\lambda+\eta(Q_m-B))$
    \EndFor

    \algphase{Choose the next mode}
    \State $u\gets$ bucket from step type and largest replica token count
    \If{bucket $u$ needs exploration}
        \State $m\gets$ next anchor or alternative sample
    \Else
        \State Score modes using Equation~\ref{eq:controller:selection}
        \State Select $m$ with budget-aware tie-breaking
        \State Update anchor to the selected mode
        \State Optionally replace $m$ with a random probe
    \EndIf

    \algphase{Execute the serving step}
    \State Execute all layers and micro-batches using mode $m$
\EndFor
\end{algorithmic}
\end{algorithm}

\vspace{-0.5em}
\subsection{Adaptive Rate Controller}
\label{sec:design:controller}
\vspace{-0.5em}

Because a mode's latency benefit varies across steps (\S\ref{sec:char:link}), \emph{step-bucketed rate control} selects boundary precision from measured step times rather than assuming fewer bytes yield faster execution. Figure~\ref{fig:overview}(b) illustrates the controller's inputs and selection logic, and Algorithm~\ref{alg:controller} summarizes the per-step loop.
\vspace{-0.5em}
\subsubsection{Control Objective and Constraint}
\label{sec:design:controller:objective}
\vspace{-0.5em}
The controller selects a mode $m$ from the four forward/return pairs in \S\ref{sec:design:overview}, each assigned a fixed offline-calibrated cost $Q_m$ independent of load, batch size, or network conditions. Calibration evaluates each pair jointly rather than summing single-direction \PPL{} changes. A mode's cost is its \PPL{} increase averaged over the calibration datasets, clipping negative changes to zero so an apparent improvement on one dataset cannot mask a loss on another. To ensure stronger compression never appears cheaper, adjacent modes with out-of-order costs are assigned their average. All costs are expressed relative to the 16/16 mode.

Let $m_k$ denote the mode chosen for step $k$ and $t_k(m_k)$ its execution time. Over $N$ observed steps, the controller seeks to minimize average step time subject to keeping average calibrated cost within a user-specified budget $B$:
\vspace{-0.5em}
\begin{equation}
\min_{\{m_k\}}
\frac{1}{N}\sum_{k=1}^{N} t_k(m_k)
\quad \text{subject to} \quad
\frac{1}{N}\sum_{k=1}^{N} Q_{m_k}\le B.
\label{eq:controller:objective}
\vspace{-0.5em}
\end{equation}
Because the controller makes one decision per step, every step carries equal weight in the average cost regardless of token count. Constraining only the average allows modes exceeding $B$ on some steps when cheaper modes offset them on others.

\vspace{-0.5em}
\subsubsection{Online Latency Estimation}
\label{sec:design:controller:estimation}
\vspace{-0.5em}
\enlargethispage{2\baselineskip}While calibrated costs remain fixed, the controller learns mode latencies online. It maps each step to a step bucket defined by step type (decode-only or mixed) and the largest token count on any attention replica, ensuring only comparable steps are grouped. Each bucket maintains a reference mode, the \emph{anchor}, with smoothed step time $A$, highlighted as 8/8 in Figure~\ref{fig:overview}(b). For each alternative mode $m$, the controller tracks a relative latency gap $g_m$ via the log ratio of its measured step time to a recent anchor observation in the same bucket, falling back to the anchor's smoothed time when unavailable. The estimated latency is $\widehat{t}_m=A\exp(g_m)$. Using a relative gap limits the impact of slowdowns affecting all modes. Because measured step time already reflects computation, communication, codec execution, and any overlap among them, no separate performance model is needed. Completed-step observations update estimates for the corresponding mode and bucket.

\vspace{-0.5em}
\subsubsection{Budget-Aware Mode Selection}
\label{sec:design:controller:selection}

{\predisplaypenalty=0 To approximate Equation~\ref{eq:controller:objective} online, the controller trades estimated latency against calibrated cost via a non-negative quality price $\lambda$:
\begin{equation}
\vspace{-0.5em}
\begin{aligned}
s_m &= A\exp(g_m)+\lambda Q_m,\\
\lambda &\leftarrow [\lambda+\eta(Q_{m_k}-B)]^+
\end{aligned}
\label{eq:controller:selection}
\end{equation}}
where $[z]^+=\max(z,0)$ clips negative values to zero and $\eta$ governs the price update rate. Above-budget selections increase the penalty on costly modes, while below-budget selections decrease it. As shown in Figure~\ref{fig:overview}(b), modes whose scores lie within a tolerance of the minimum, based on observed timing variability, are treated as tied. The controller selects the lowest-cost tied mode, except when recent average calibrated cost falls below $B/2$, in which case it selects the fastest tied mode.

\begin{table}[b]
\vspace{-1em}
\centering\footnotesize
\caption{\textit{Hardware configurations.}}
\label{tab:hardware}
\setlength{\tabcolsep}{3pt}
\begin{tabular}{lllrl}
\toprule
Setting & GPU & CPU & Memory & Network fabric \\
\midrule
\Hone{} & \aSixT{} & EPYC 7302 & 48\,GB & \RoCE{} \\
\Htwo{} & \aOne{} & EPYC 7763 & 40\,GB & HDR 200 \IB{} \\
\Hthree{} & \hOne{} & Xeon 8468 & 80\,GB & HDR 200 \IB{} \\
\bottomrule
\end{tabular}
\vspace{-1.4em}
\end{table}

In each new bucket, the controller first explores by alternating between the anchor and other modes to learn relative latencies. Afterward, it executes a \emph{random probe} with 2\% probability per decision, trying a random mode to keep latency estimates current without updating the anchor. Both exploration trials and random probes count toward the quality budget.

\vspace{-0.5em}
\section{Methodology}
\label{sec:method}
\vspace{-0.5em}
\setcounter{topnumber}{1}\textbf{Hardware and Implementation.}
Table~\ref{tab:hardware} lists the hardware configurations. The deployments use the \IB{} and \RoCE{} networks measured in \S\ref{sec:char:link}. Attention and \FFN{} groups run on separate nodes, arranged according to the $m$A$n$F-TP/DP notation defined in \S\ref{sec:char}. We build on vLLM 0.26.0 with its \afd{} plugin~\cite{kwon2023vllm,vllm2026afd}, PyTorch 2.11.0, and Triton 3.6.0. Timing runs enable \DBO{} and disable prefix caching. Decode-only steps replay captured CUDA graphs, whereas mixed steps execute without graph replay. Each attention engine schedules at most 2,048 tokens per step, except for the codec runs, the \Mixtral{} controller runs, and the end-to-end accuracy runs on \Hthree{}, which use vLLM's H100 default of 8,192 tokens.

\textbf{Models and Workloads.}
We evaluate the five models summarized in Table~\ref{tab:models}~\cite{deepseekai2024v2,dai2024deepseekmoe,qwen2025qwen3,qwen2026qwen36,jiang2024mixtral}. Serving workloads include \sg{}, \lb{}, and Azure conversation traces~\cite{patel2024splitwise}, run under fixed concurrency, stepped user loads, and trace replay. Quality evaluation covers \WT{}, \SG{}, \gsm{}, \human{}, and \LB{}, with zero-shot results on \piqa{}~\cite{bisk2020piqa}, \winogrande{}~\cite{sakaguchi2020winogrande}, \hellaswag{}~\cite{zellers2019hellaswag}, \arceasy{}, \arcchallenge{}~\cite{clark2018arc}, and \lambada{}~\cite{paperno2016lambada} reported in Appendix~\ref{sec:appendix:zeroshot}.

\begin{table}[t]
\vspace{-1em}
\centering\footnotesize
\caption{\textit{Evaluated models. $d$ is the hidden size.}}
\label{tab:models}
\setlength{\tabcolsep}{3pt}
\begin{tabular}{lrrrrr}
\toprule
Model & Layers & $d$ & Routed & Shared & Top-$k$ \\
\midrule
\DSVL{}         & 27 & 2048 & 64  & 2 & 6 \\
\DSMoE{}        & 28 & 2048 & 64  & 2 & 6 \\
\QwenThree{}    & 48 & 2048 & 128 & \texttt{-} & 8 \\
\QwenThreeSix{} & 40 & 2048 & 256 & 1 & 8 \\
\Mixtral{}      & 32 & 4096 & 8   & \texttt{-} & 2 \\
\bottomrule
\end{tabular}
\vspace{-2em}
\end{table}

\textbf{Baselines and Controller Settings.}
We compare against native BF16 \afd{} and \fwdEight{}, which compresses only the forward direction, following Step-3 and DeepEP~\cite{stepfun2025step3,zhao2025deepep}. Because \fwdEight{} sends INT8 activations via \riptide{}'s forward codec and returns plain BF16 outputs, comparing against \fwdEight{} isolates the benefit of compressing the return direction. On \Hthree{}, where GPUs support FP8, we also evaluate DeepEP's FP8 codec~\cite{zhao2025deepep}. \texttt{DeepEP-8} sends FP8 forward activations with BF16 returns, while our extension \texttt{DeepEP-8/8} returns FP8 outputs as well. All methods share the same NCCL point-to-point transport with GPUDirect RDMA disabled, so performance differences come from the codecs. \ripEightEight{} compresses both directions to INT8, while \ripSixEight{} and \ripSixSix{} lower the forward direction or both directions to INT6. \riptide{} uses integer quantization rather than FP8 because \Hone{} and \Htwo{} lack native FP8 support. Each pair in a method name denotes forward/return bit widths. Appendix~\ref{sec:appendix:codec} evaluates ablations that remove individual components of \riptide{}. Native BF16 bypasses the codec, whereas the controller's 16/16 mode transmits rotated BF16 values to maintain compatibility with folded weights. We set the controller's quality budget $B$, defined in \S\ref{sec:design:controller:objective}, to 0.11 by default. This value matches the resolution of our \PPL{} calibration, computed as the rounded median half-width of the 95\% \texttt{CI}s of rotated BF16 and 8/8 across five models on \WT{}, \SG{}, and \gsm{}, as detailed in Appendix~\ref{sec:appendix:budget}.

\enlargethispage{2\baselineskip}\textbf{Measurements.} We report time to first token (\TTFT{}), time per output token (\TPOT{}), and output-token throughput (\TPUT{}). Speedups and throughput gains are measured relative to BF16 on the same hardware, model, layout, and workload. BF16 is repeated in every comparison and averaged. For repeated comparisons, we take the median run of each configuration and average the speedups.

\begin{figure*}[t]
\centering
\includegraphics[width=\textwidth]{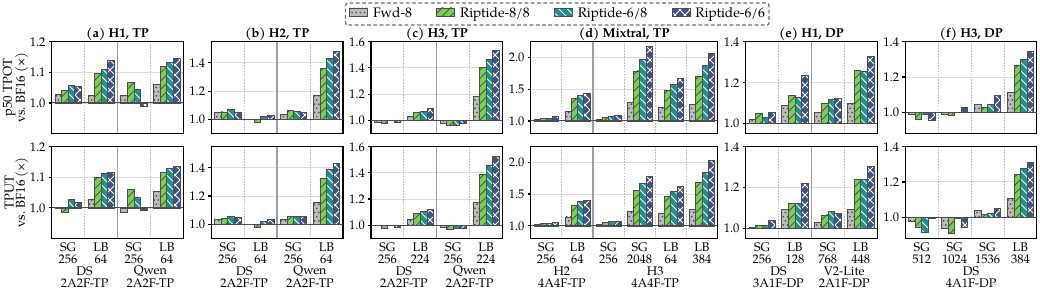}
\vspace{-2.4em}
\caption{\textit{Median (p50) \TPOT{} speedup (top) and output-token throughput (bottom) relative to BF16 across TP and DP deployments. Values below SG and LB indicate concurrent users. DS, Qwen, and V2-Lite denote }\DSMoE{}\textit{, }\QwenThree{}\textit{, and }\DSVL{}\textit{, respectively. Higher is better.}}
\label{fig:eval_tpot}
\label{fig:eval_tput}
\vspace{-0.9em}
\end{figure*}

\begin{figure*}[t]
\centering
\includegraphics[width=\textwidth]{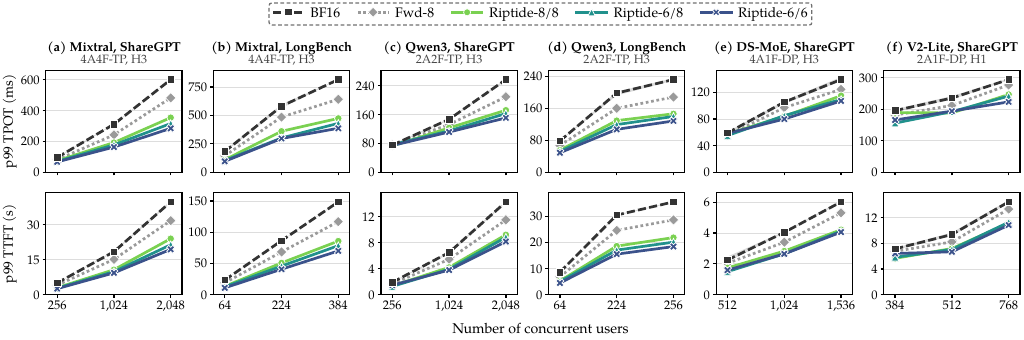}
\vspace{-2.6em}
\caption{\textit{Tail latency as load increases. BF16 shows the mean of three reference runs with their range shaded. Lower is better.}}
\label{fig:eval_load}
\vspace{-1.3em}
\end{figure*}

We measure end-to-end accuracy via \gsm{} accuracy and HumanEval pass@1 using lm-evaluation-harness~\cite{gao2024harness,cobbe2021gsm8k,chen2021humaneval}, testing paired differences with exact McNemar tests~\cite{mcnemar1947sampling}. Offline \PPL{} evaluation follows the sampling and confidence-interval procedure in \S\ref{sec:char:dir}. We calibrate the controller's costs offline from \PPL{} before serving and evaluate end-to-end accuracy separately at each fixed precision.

\vspace{-0.5em}
\section{Evaluation}
\label{sec:eval}

\subsection{Riptide Performance and Quality}
\label{sec:eval:codec}
\vspace{-0.5em}

\looseness=-1 \textbf{Serving latency.} Figure~\ref{fig:eval_tpot} compares \fwdEight{} and \riptide{} across precisions, platforms \Hone{}--\Hthree{}, and TP/DP layouts. On \lb{}, \ripSixSix{} cuts median (p50) \TPOT{} on \Hthree{} by 1.53$\times$ for \QwenThree{} at 224 users and 1.67$\times$ for \Mixtral{} at 64 users, compared with 1.18$\times$ and 1.21$\times$, respectively, for \fwdEight{}. Speedups grow with load because larger batches produce larger boundary messages, making transfers a larger fraction of each step. For \Mixtral{} on \Hthree{} with \sg{}, the speedup of \ripSixSix{} climbs from 1.08$\times$ at 256 users to 2.17$\times$ at 2,048 users, outperforming \fwdEight{} by 1.68$\times$ at 2,048 users. In DP layouts, speedups reach 1.33$\times$ for \DSVL{} on \Hone{} and 1.34$\times$ for \DSMoE{} on \Hthree{}. Gains vary across settings because compression pays off only when saved transfer time exceeds codec overhead. For \Mixtral{} on \lb{} at 64 users, compression is effective because mixed steps account for 73.5\% of BF16 step time and shorten substantially. By contrast, \ripSixSix{} reaches only 0.99$\times$ for \QwenThree{} on \Hone{} with \sg{} at 256 users, motivating adaptive precision. On \Hthree{} with \sg{}, the load at which compression pays off depends on the model. \Mixtral{}, with twice the hidden size, already achieves 1.06$\times$ to 1.08$\times$ at 256 users. \QwenThree{} stays between 0.94$\times$ and 1.01$\times$ at 256 and 1,024 users before reaching 1.10$\times$ at 2,048 users, while \DSMoE{} in 4A1F-DP stays between 0.95$\times$ and 1.03$\times$ at 512 and 1,024 users before reaching 1.03$\times$ to 1.09$\times$ at 1,536.

\enlargethispage{\baselineskip}\setcounter{topnumber}{2}\textbf{Output throughput.} Figure~\ref{fig:eval_tput} reports the corresponding token throughput. On \lb{}, \ripSixSix{} improves \TPUT{} on \Hthree{} by 1.52$\times$ for \QwenThree{} at 224 users, and by 1.63$\times$ and 2.03$\times$ for \Mixtral{} at 64 and 384 users, respectively. In DP layouts, throughput gains reach 1.31$\times$ on both \Hone{} and \Hthree{}. These improvements occur because the same workload finishes sooner. Lower median \TPOT{} does not guarantee higher throughput, however, because median \TPOT{} summarizes per-request averages rather than total workload completion time. Table~\ref{tab:appendix:ladder} lists every setting of the codec comparison on \Hone{}.

\begin{figure}[t]
\centering
\vspace*{2pt}
\includegraphics[width=\columnwidth]{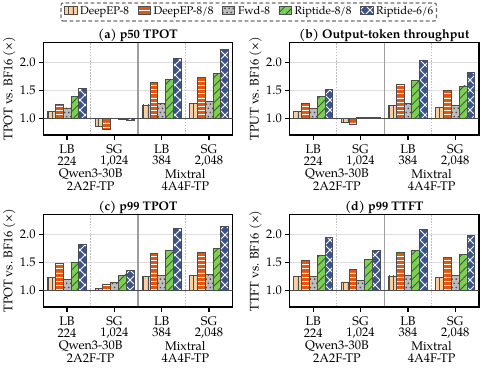}
\vspace{-2.3em}
\caption{\textit{Comparison with DeepEP on \Hthree{} across user counts. DeepEP uses FP8, whereas \fwdEight{} and \riptide{} use integer quantization. Higher is better.}}
\label{fig:eval_deepep}
\vspace{-1.5em}
\end{figure}

\looseness=-1 \textbf{Tail latency.} Figure~\ref{fig:eval_load} plots p99 \TPOT{} and p99 \TTFT{} across concurrent user counts. For \Mixtral{} on \SG{} at 2,048 users, \ripSixSix{} cuts p99 \TPOT{} by 2.11$\times$. Tail latency improves even when the median does not. For \DSMoE{} on \Hthree{} with 1,024 \SG{} users, \ripEightEight{} has a median \TPOT{} speedup of 0.98$\times$ in Figure~\ref{fig:eval_tpot} yet reduces p99 \TPOT{} by 1.25$\times$ and p99 \TTFT{} by 1.43$\times$. The p99 \TTFT{} is determined by the start of each run, when all users submit initial prompts together and later prompts queue behind earlier prefills. Because prefill chunks generate the largest boundary messages, as shown in \S\ref{sec:char:bytes}, compressing them drains queued prompts faster. Consequently, \ripEightEight{} cuts p99 \TTFT{} by 1.66$\times$ to 1.76$\times$ for \Mixtral{} and 1.26$\times$ to 1.31$\times$ for \DSVL{}, whereas \fwdEight{} achieves only 1.22$\times$ to 1.27$\times$ for \Mixtral{} because it leaves returns in BF16.

\begin{figure*}[t]
    \centering
    \includegraphics[width=\textwidth]{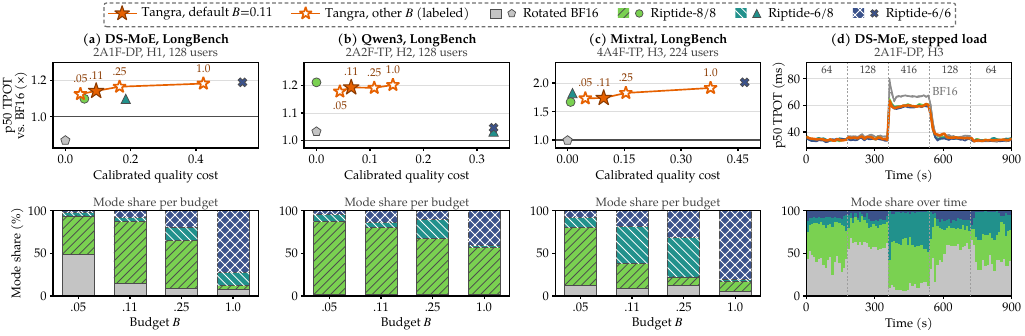}
    \vspace{-2.5em}
    \caption{\textit{Budget sweeps for three models in (a--c), with budget $B$ labeled next to each star. Higher and further left is better. Panel (d) shows median \TPOT{} and mode shares under a stepped load at $B=0.11$, with user counts along the top.}}
    \label{fig:eval_controller}
    \vspace{-1.1em}
\end{figure*}

\textbf{Comparison with DeepEP.} Figure~\ref{fig:eval_deepep} compares \riptide{} with DeepEP's FP8 codec. For \QwenThree{} on \lb{}, \texttt{DeepEP-8} reaches a median \TPOT{} speedup of 1.12$\times$, versus 1.18$\times$ for \fwdEight{}, which compresses the same direction to INT8. Compressing the return direction as well raises the speedup to 1.25$\times$ for \texttt{DeepEP-8/8} and 1.40$\times$ for \ripEightEight{}. Because \texttt{DeepEP-8/8} and \ripEightEight{} transfer nearly the same byte volume, the gap comes primarily from codec execution. \ripSixSix{} transmits a quarter fewer bytes than \ripEightEight{} and reaches 1.53$\times$. On \sg{} with \QwenThree{}, messages are smaller, so codec time matters more. \ripEightEight{} stays at 0.99$\times$, while \texttt{DeepEP-8} and \texttt{DeepEP-8/8} drop to 0.86$\times$ and 0.80$\times$, respectively. In this setting, both DeepEP variants accelerate decode-only steps relative to BF16 but slow down mixed steps. Because mixed steps run without graph replay, the host launches each conversion separately. A DeepEP conversion takes 55--67\,$\mu$s for up to 2,048 tokens, compared with 14--22\,$\mu$s for a \riptide{} codec kernel, which is a main reason for the longer mixed steps. \ripEightEight{} also lowers p99 \TPOT{} more, achieving 1.50$\times$ on \lb{} and 1.27$\times$ on \sg{} versus 1.47$\times$ and 1.11$\times$, respectively, for \texttt{DeepEP-8/8}, because the longest steps are mixed steps where \riptide{} is faster. For \Mixtral{}, every method is faster than BF16 at both loads because its hidden size is twice as large, doubling bytes per token. \ripEightEight{} reaches 1.70$\times$ on \lb{} and 1.79$\times$ on \sg{}, compared with 1.64$\times$ and 1.74$\times$, respectively, for \texttt{DeepEP-8/8}, while \ripSixSix{} leads at 2.07$\times$ and 2.23$\times$ by sending the fewest bytes. Relative to \texttt{DeepEP-8} on \sg{}, \ripEightEight{} reduces median \TPOT{} by 1.42$\times$ and \ripSixSix{} by 1.76$\times$ because \texttt{DeepEP-8} leaves returns uncompressed.

\pagebreak \textbf{Latency and quality trade-off.} Lower precision trades quality for latency. Across \Hone{} settings, \ripSixSix{} saves 62\% of boundary bytes and reduces median \TPOT{} by 1.13$\times$ in the median setting and by up to 1.33$\times$, while raising mean \PPL{} by 0.53\% because 6 bits provide only a quarter of the quantization levels of 8 bits. \ripEightEight{} saves 50\% of bytes with a 0.02\% mean \PPL{} increase, trading roughly a third of the latency gain of \ripSixSix{} for nearly unchanged quality. \fwdEight{} saves only 25\% of bytes, yielding the smallest speedup. Moreover, the fastest fixed precision depends on the workload. \ripSixSix{} wins in most settings, yet for \QwenThree{} on \Hone{} with \sg{} at 256 users, \ripSixSix{} reaches 0.99$\times$ while \ripEightEight{} reaches 1.07$\times$. Because no single fixed precision excels on both latency and quality, \sysname{} selects precision per step, as evaluated in \S\ref{sec:eval:controller}.

\begin{table}[t]
\vspace*{-7pt}
\caption{\textit{End-to-end accuracy in percent. BF16 reports the lowest and highest of three runs. An asterisk marks a significant difference from all three BF16 runs under paired McNemar tests at $p<0.05$.}}
\label{tab:quality:served}
\centering
\footnotesize
\setlength{\tabcolsep}{1.7pt}
\begin{tabular}{llcrrrr}
\toprule
 & & & & \multicolumn{3}{c}{\riptide{}} \\
\cmidrule(lr){5-7}
Model & Task & BF16 & Fwd-8 & 8/8 & 6/8 & 6/6 \\
\midrule
\DSVL{} & \gsm{} & 36.4--38.1 & 37.1 & 36.2 & 37.0 & 37.8 \\
 & \human{} & 28.0--29.3 & 28.7 & 27.4 & 29.9 & 29.3 \\
\midrule
\DSMoE{} & \gsm{} & 16.9--17.3 & 18.1 & 17.7 & 17.6 & 17.1 \\
 & \human{} & 23.8--24.4 & 25.0 & 24.4 & 24.4 & 23.8 \\
\midrule
\QwenThree{} & \gsm{} & 90.1--90.2 & 89.8 & 89.6 & 89.8 & 89.5 \\
 & \human{} & 29.9--31.1 & 31.7 & 30.5 & 31.7 & 34.8 \\
\midrule
\QwenThreeSix{} & \gsm{} & 41.1--41.3 & 38.7$^{*}$ & 38.6$^{*}$ & 42.1 & 40.3 \\
 & \human{} & 62.2 & 60.4 & 61.6 & 61.0 & 61.6 \\
\midrule
\Mixtral{} & \gsm{} & 58.2--58.9 & 59.1 & 59.9 & 59.2 & 57.6 \\
 & \human{} & 32.3 & 32.9 & 33.5 & 33.5 & 34.8 \\
\bottomrule
\end{tabular}
\vspace{-2em}
\end{table}

\textbf{End-to-end accuracy.} Because perplexity evaluates fixed text rather than generated answers, we also serve models with \sysname{} on \Hthree{} at each fixed precision, using 2A2F-TP or, for \Mixtral{}, 4A4F-TP, and score their \gsm{} and \human{} responses. Table~\ref{tab:quality:served} reports \gsm{} accuracy and \human{} pass@1 for all five models. Only \QwenThreeSix{} shows significant drops against all three BF16 runs, losing 2.4--2.7 percentage points on \gsm{} with \fwdEight{} and \ripEightEight{}. On \gsm{}, \ripEightEight{} also differs significantly from one of the three BF16 runs, scoring lower on \DSVL{} and higher on \Mixtral{}.

\textbf{Offline quality.} Across five models and five datasets, the largest \PPL{} increases are 0.30\%, 0.46\%, and 1.16\% for \ripEightEight{}, \ripSixEight{}, and \ripSixSix{}, respectively. These increases grow at lower precision because 6 bits offer only a quarter of the quantization levels of 8 bits. Zero-shot accuracy changes little, with three of 120 comparisons against BF16 reaching unadjusted $p<0.05$. Appendix~\ref{sec:appendix:quality} reports the full results.

\vspace{-0.5em}
\subsection{Adaptive Rate Control}
\label{sec:eval:controller}
\vspace{-0.5em}

\textbf{Speed at a given budget.} Figure~\ref{fig:eval_controller}(a--c) plots budget sweeps from $B=0.05$ to $1.0$ for three models on \lb{}. Larger budgets generally lower latency because the controller allocates more steps to 6-bit modes, which send a quarter fewer bytes than 8/8. For \DSMoE{}, \TPOT{} speedup climbs from 1.12$\times$ to 1.18$\times$, approaching the 1.19$\times$ of \ripSixSix{}. \Mixtral{} spans a wider range, from 1.73$\times$ to 1.91$\times$, because its hidden size is twice as large and mixed steps consume 91\% of step time under rotated BF16, the controller's uncompressed 16/16 mode. Gains stem largely from mixed steps, which carry prefill chunks and therefore larger messages, as shown in Appendix~\ref{sec:appendix:sweeps}. Accordingly, speedup tracks the fraction of mixed steps using the 6/6 mode, rising from 20\% at $B=0.05$ to 68\% at $B=1.0$. Fixed-precision \ripSixSix{}, which runs all mixed steps in 6/6, reaches 2.01$\times$. At the default budget, the controller achieves median \TPOT{} speedups of 1.14$\times$, 1.19$\times$, and 1.74$\times$ over BF16 on \DSMoE{}, \QwenThree{}, and \Mixtral{}, respectively, at calibrated quality costs 5.7$\times$, 5.1$\times$, and 4.9$\times$ lower than those of \ripSixSix{}.

\enlargethispage{\baselineskip}\textbf{Separate forward and return precision.} Decoupling forward and return precision gives the controller a mode between 8/8 and 6/6. For \Mixtral{} in Figure~\ref{fig:eval_controller}(c), lowering only forward precision from 8 to 6 bits lifts \TPOT{} speedup from 1.67$\times$ to 1.82$\times$ while raising calibrated cost only from 0.008 to 0.013. Lowering return precision as well reaches 2.01$\times$ but pushes cost to 0.468, because \Mixtral{} is more sensitive to return quantization, as shown in \S\ref{sec:char:dir}. For the same reason, Appendix~\ref{sec:appendix:widths} shows that 6/8 preserves quality better than 8/6 on \DSMoE{} and \Mixtral{} and matches it within uncertainty on the other three models, even though both transfer identical byte counts. Thus, 6/8 captures nearly half the extra speedup of 6/6 while staying within the default budget on every step. \QwenThree{} shows no such advantage because both directions have similar sensitivity, giving 6/8 and 6/6 the same calibrated cost.

\textbf{Choosing the mode online.} The fastest fixed precision at these loads varies across models. \ripSixSix{} leads on \DSMoE{} and \Mixtral{}, whereas on \QwenThree{}, \ripEightEight{} reaches 1.21$\times$ while \ripSixSix{} reaches only 1.05$\times$ despite sending fewer bytes. This gap arises in mixed steps, which occupy 88\% of step time under 8/8. As shown in Appendix~\ref{sec:appendix:sweeps}, \QwenThree{} mixed steps run faster than rotated BF16 only in 8/8 and take roughly as long in 6/8 or 6/6. Because the controller measures step times directly during serving, it needs no step times collected before serving and identifies 8/8 as fastest for \QwenThree{}. At the default budget, the controller assigns 94\% of mixed steps to 8/8 and achieves 1.19$\times$, within 2\% of fixed-precision 8/8, with the small gap coming from the remaining 6\% of mixed steps exploring other modes. Mode selection and latency updates take a median of 43.0--45.2\,$\mu$s on the host, excluding cross-GPU synchronization, or roughly 0.05\% of step time, because each decision merely updates running averages and compares four scores. Switching modes adds no measurable step latency, as shown in Appendix~\ref{sec:appendix:switching}, because all modes share the same weights and buffers.

\enlargethispage{\baselineskip}\textbf{Adapting to load changes.} Figure~\ref{fig:eval_controller}(d) plots median \TPOT{} and mode shares for \DSMoE{} on \Hthree{} at the default budget as load rises from 64 to 416 users and falls back. Compression yields larger benefits at peak load because larger batches send larger messages, raising the speedup of fixed-precision 8/8 from 1.04$\times$ at 128 users to 1.11$\times$ at 416 users. The controller therefore lowers the share of rotated BF16 from roughly 59\% to 11\% and raises 6/8 from 7\% to 39\%, reversing both shifts once load drops. At peak load, the controller matches the 1.12$\times$ speedup of fixed-precision 6/8 at a calibrated cost of 0.110 versus 0.185, a 41\% reduction, because nearly half of its steps run in the lower-cost 8/8 mode.

Appendix~\ref{sec:appendix:controller} evaluates lighter loads, additional stepped loads, a longer workload, and the Azure conversation trace, where the controller stays within 4\% of \ripSixSix{} latency at 7.8$\times$ lower calibrated quality cost.

\vspace{-0.5em}
\subsection{Norm-Fused Codec and Weight Folding}
\label{sec:eval:ablation}
\vspace{-0.5em}
\begin{figure}[t]
    \centering
    \includegraphics[width=\columnwidth]{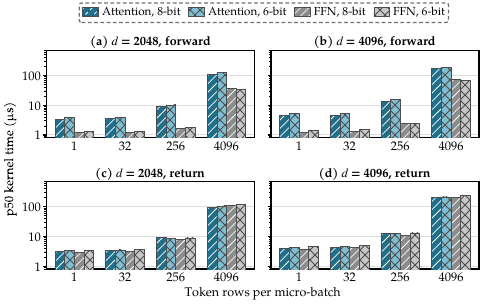}
    \vspace{-2.5em}
    \caption{\textit{Codec kernel times on \Hone{}, excluding network transfers. Attention kernels include residual addition and RMSNorm.}}
    \label{fig:eval:codec_timing}
    \vspace{-1.5em}
\end{figure}

\textbf{Norm-fused boundary codec.} \riptide{} executes the attention-side codec inside the residual-addition and RMSNorm kernel, avoiding a separate kernel launch for each encode and decode and a second memory pass over activations. As shown in Figure~\ref{fig:eval:codec_timing}, kernel times remain nearly flat up to 32 token rows, where fixed launch and transform latency dominates, then grow with tensor size. At 256 rows, forward encoding takes 9.0--10.2\,$\mu$s at $d=2048$ and 13.6--15.9\,$\mu$s at $d=4096$, while return encoding takes 8.0--8.9 and 11.3--13.1\,$\mu$s, respectively. Compression pays off here because 8-bit packing removes 0.5\,MB per message at $d=2048$, saving roughly 106\,$\mu$s at the \RoCE{} bandwidth in Table~\ref{tab:link}, while combined forward encoding and decoding take only 10.7\,$\mu$s. Switching from 8 to 6 bits adds at most 1.3 and 2.3\,$\mu$s per kernel at the two hidden sizes, respectively, because each value is split into 4-bit and 2-bit fields, while cutting payload bytes by 25\% excluding scale metadata.

\textbf{Format-invariant folding.} Because folded weights absorb the inverse rotation, the \FFN{} GPU only unpacks and scales each forward message. At 256 rows, decoding takes 1.7--1.8\,$\mu$s at $d=2048$ and 2.4\,$\mu$s at $d=4096$, making it the shortest codec kernel in Figure~\ref{fig:eval:codec_timing}. Sharing one folded format across all precisions also saves memory by serving every mode from one weight copy. If BF16 steps required unrotated weights, \FFN{} GPUs would need a second, unfolded copy occupying from 19.9\,GB for \DSVL{} to 60.1\,GB for \Mixtral{}, or two-thirds of the \FFN{} layer weights, as listed in Appendix~\ref{sec:appendix:codec_timing}. Appendix~\ref{sec:appendix:ladder} compares \riptide{} with implementations that lack fusion or both fusion and folding.

\vspace{-0.5em}
\section{Related Work}
\label{sec:related}
\vspace{-0.5em}

\textbf{Attention--FFN disaggregation.} Prior systems place attention and experts on separate accelerator pools~\cite{zhu2025megascaleinfer,stepfun2025step3,zhang2025janus,xiao2025xdeepserve}, overlap communication with computation~\cite{zhu2025megascaleinfer,stepfun2025step3,zhang2025janus}, reconfigure expert placement~\cite{li2026afore}, extend the split to training~\cite{zeng2026disagmoe}, or characterize when \afd{} is beneficial~\cite{wu2026howfar,liu2026revealing,hadidi2026split,fu2026fastafd}. KTransformers, Fiddler, and Myla introduce a similar boundary within one host by running some or all routed experts on the CPU~\cite{chen2025ktransformers,kamahori2025fiddler,yadav2026myla}. Whereas these systems decide where computation executes, \sysname{} preserves the \afd{} layout and adapts how many bits cross the boundary at each step.

\textbf{Compression in LLM systems.} Prior methods compress expert traffic~\cite{stepfun2025step3,zhao2025deepep,liu2026echomoe,umeike2026orion} or tensor-parallel traffic~\cite{hansen2024communication,li2024flashcomm,liu2026taco} using fixed bit widths across steps, even though benefits depend on interconnect speed~\cite{bian2024compressing}. FastAFD, for example, sends FP8 activations to experts and returns BF16 outputs~\cite{fu2026fastafd}. For pipeline-parallel training, TAH-Quant assigns 3 or 4 bits per activation tile by entropy in a fixed ratio~\cite{he2025tahquant}. Other work compresses model state, including expert weights~\cite{yadav2026mira,umeike2026xami}, offloaded weights~\cite{joo2024endor}, and KV caches~\cite{liu2024cachegen,joo2025mustafar}. Among adaptive systems, QuantPipe and CacheGen adapt to network bandwidth~\cite{wang2023quantpipe,liu2024cachegen}, and MorphServe swaps quantized layers under load~\cite{su2025morphserve}. In contrast, \sysname{} selects forward and return precision at every step using measured step times and a quality budget.

\textbf{Rotation-based quantization.} Rotations improve low-bit accuracy for weights~\cite{chee2023quip} and activations~\cite{ashkboos2024quarot,liu2025spinquant}, and FlatQuant learns transforms fused with quantization~\cite{sun2025flatquant}. For \MoE{} models, MoEQuant applies Hadamard rotation before weight quantization~\cite{hu2025moequant}, and EAQuant folds per-channel scales into routers and experts~\cite{fu2025eaquant}. These methods quantize a model once. \riptide{} instead rotates messages whose precision varies at runtime, so every precision, including BF16, shares one rotated representation and one set of folded weights.

\vspace{-0.5em}
\section{Conclusion}
\label{sec:conclusion}
\vspace{-0.5em}
Our characterization shows that the two directions across an \afd{} boundary tolerate different levels of quantization error, and that boundary message sizes vary by up to 32$\times$ across serving steps. To select boundary precision per direction and per step, \sysname{} pairs \riptide{}, a bidirectional boundary codec, with an online, step-bucketed rate controller. \riptide{} compresses both directions using one rotated format and one set of folded weights for every precision. Forward and return precision can therefore change between steps without modifying weights. Meanwhile, the rate controller learns the fastest modes during serving while keeping quality cost within a user-specified budget. Across three GPU platforms and two network fabrics, \riptide{} cuts median \TPOT{} by up to 2.2$\times$ and raises output-token throughput by up to 2.03$\times$ relative to native BF16. By also compressing the return direction, \riptide{} reduces median \TPOT{} by up to 1.42$\times$ at 8 bits and 1.76$\times$ at 6 bits relative to DeepEP's forward-only FP8 codec. On a production conversation trace with \DSMoE{}, the rate controller stays within 4\% of fixed 6-bit latency at 7.8$\times$ lower calibrated quality cost. Across three models on \lb{}, the controller at its default budget reduces median \TPOT{} by up to 1.74$\times$ relative to BF16 with a 4.9$\times$ lower calibrated quality cost than fixed 6-bit transfers.

\setlength{\bibsep}{5pt plus 2pt minus 1pt}
\bibliography{refs}
\bibliographystyle{tangra}

\section*{AI Usage Disclosure}
The authors directed the research and made all technical and experimental decisions. AI tools assisted with coding, data analysis, and writing. The authors verified all code and experimental results and take full responsibility for the content of this paper.

\clearpage
\appendix
\setlength{\parskip}{5pt plus 1pt minus 0.5pt}

\setcounter{table}{5}
\raggedbottom\renewcommand{\topfraction}{0.9}\renewcommand{\textfraction}{0.05}\renewcommand{\bottomfraction}{0.5}\renewcommand{\floatpagefraction}{0.8}\setcounter{topnumber}{3}

\setlength{\textfloatsep}{10pt plus 2pt minus 2pt}\setlength{\dbltextfloatsep}{10pt plus 2pt minus 2pt}\setlength{\floatsep}{10pt plus 2pt minus 2pt}\setlength{\dblfloatsep}{10pt plus 2pt minus 2pt}
\section{Measurement Details}
\label{sec:appendix:protocol}

\textbf{Perplexity.}
We compute 95\% confidence intervals using 1,000 paired bootstrap resamples of the evaluated texts with seed 0, pairing the same texts for BF16 and the compressed configuration. Perplexity is the exponential of the mean per-text loss.

\textbf{Task accuracy.}
The end-to-end \gsm{} evaluation uses all 1,319 test questions with eight-shot prompts, and \human{} uses all 164 problems with zero-shot prompts, generating up to 1,024 tokens. Both tasks apply greedy decoding so sampling introduces no variance across configurations. Attention and \FFN{} each run on two \Hthree{} GPUs with TP, or four GPUs for \Mixtral{}. Offline zero-shot tasks use full evaluation splits and keep the dense \FFN{} first layer of DeepSeek models in BF16, whereas perplexity tests compress this layer.

\begin{table}[!b]
\caption{\textit{Mean input and output tokens per request. Ranges span the evaluated user counts. \DSMoE{} is capped at 4{,}096 tokens.}}
\label{tab:appendix:workloads}\renewcommand{\arraystretch}{1.18}
\vspace{0.4em}
\centering\footnotesize
\setlength{\tabcolsep}{3pt}
\begin{tabular}{lrrrr}
\toprule
 & \multicolumn{2}{c}{ShareGPT} & \multicolumn{2}{c}{LongBench} \\
\cmidrule(lr){2-3}\cmidrule(lr){4-5}
Model & Input & Output & Input & Output \\
\midrule
\DSVL{} & 157--176 & 503--526 & 3,806--3,886 & 359--364 \\
\DSMoE{} & 131--146 & 466--483 & 2,142--2,229 & 310--319 \\
\QwenThree{} & 137--157 & 443--455 & 3,481--3,814 & 343--350 \\
\Mixtral{} & 173--189 & 502--539 & 3,844--4,012 & 360--371 \\
\bottomrule
\end{tabular}
\end{table}

\textbf{Fixed-concurrency workloads.}
Each user submits a new request immediately upon completion of the previous one. A run discards one warm-up request per user to exclude start-up effects, then measures four requests per user with fixed output lengths so every configuration performs identical work. Table~\ref{tab:appendix:workloads} lists the mean input and output lengths of each workload. Because of its longer prompts, \lb{} requires more prefill chunks than \sg{}.

\textbf{Azure trace.}
We replay the last 15-minute window of the conversation trace, minutes 44 to 59, containing 3,823 requests with median lengths of 1,037 input and 186 output tokens. Arrival times and token counts come from the trace, while prompt text is drawn from ShareGPT because the trace omits text. We stretch inter-arrival times by 1.41$\times$ to average 3.0 requests per second, keeping the request rate below what BF16 can sustain.

\textbf{Kernel timing.}
We time each codec kernel over a 200\,ms window with Triton's CUDA-graph benchmark, excluding network transfers, expert computation, and load-time weight folding.

\textbf{Controller settings.}
Table~\ref{tab:appendix:ctrl_settings} lists the controller settings, which remain identical across all models and platforms. The tie tolerance spans three standard errors of the measured latency gap because comparisons repeat at every step, and a narrower tolerance would switch modes by chance too frequently. When a measured latency gap diverges from its estimate long enough to trigger the cumulative-sum (CUSUM) change detector, the controller re-explores the step bucket. Step buckets use the largest token count across attention replicas because all replicas pad decode batches to that size. Each bucket initializes in the most compressed mode whose calibrated cost does not exceed that of the 16/16 mode, avoiding early steps in a slower mode with no quality benefit. Exploration gathers ten samples per mode because timing noise makes smaller samples unreliable. Resampling recorded step times of the 16/16 and 8/8 modes showed that three samples picked a mode over 1\% slower in 5.5\% of trials, versus 1.0\% for ten samples. Among tied modes with equal calibrated cost, the controller chooses the smallest payload so timing noise does not favor the 16/16 mode over a compressed mode of equal cost. Random probes begin after exploration to keep latency estimates of non-selected modes current and detect when another mode becomes faster.

\begin{table}[t]
\caption{\textit{Controller settings.}}
\label{tab:appendix:ctrl_settings}\renewcommand{\arraystretch}{1.18}
\centering
\footnotesize
\setlength{\tabcolsep}{3pt}
\begin{tabular}{ll}
\toprule
Setting & Value \\
\midrule
Decode-only buckets & Padded tokens, powers of two \\
Mixed-step buckets & Total tokens, powers of two \\
Exploration & 10 samples per mode \\
Random probes & 2\% of decisions \\
Latency smoothing factor & 0.1 \\
Price update rate $\eta$ & 0.005 ($\lambda$ in s per \% cost) \\
Tie tolerance & Larger of 1\% and 3 standard errors \\
Recent average cost & Last 500 steps \\
Change detection & CUSUM, drift 0.5, threshold 8 \\
\bottomrule
\end{tabular}
\end{table}

\textbf{Budget sweep setup.}
For each budget, the controller starts without latency estimates, processes warm-up requests excluded from the results, and then serves two user counts in ascending order while retaining its estimates. The sweeps and codec comparison are separate runs, with speedups measured relative to each run's own BF16 references. The controller's cost averages all measured steps, including exploration, whereas fixed modes use their calibrated cost.

\enlargethispage{\baselineskip}\textbf{Stepped loads.}
{\tightpar{}Each run consists of five 180\,s phases in which every user issues one request at a time. Of the four stepped loads, those in Figure~\ref{fig:appendix:stepped}(c, d) use \lb{}, while those in Figures~\ref{fig:eval_controller}(d) and~\ref{fig:appendix:stepped}(b) take only request lengths from the same 15-minute window of the Azure trace. Arrival times are ignored because the number of users sets the load. Latency is computed over completed requests against the mean of BF16 runs in the same phase. Per-phase statistics discard requests issued during the first 30\,s of each phase, whereas timelines include them and group requests by completion time in 10-second windows, so points immediately after a load change may include earlier requests. Mode shares are the fraction of steps run in each mode, counted on one attention GPU.\par}

\setlength{\parskip}{5.5pt plus 1pt minus 0.5pt}
\section{Codec Evaluation}
\label{sec:appendix:codec}

\subsection{Codec Comparison}
\label{sec:appendix:ladder}

\looseness=1 To assess \riptide{}'s execution design, we compare \ripEightEight{} against two ablations, \texttt{RotQ} and \texttt{RotQ+Fold}. \texttt{RotQ} uses separate codec kernels and applies the inverse rotation after dequantization on the receiver, as in prior activation compression~\cite{liu2026taco}. \texttt{RotQ+Fold} instead folds the inverse rotation of forward activations into the router and expert input weights. \ripEightEight{} additionally fuses the attention-side codec into the residual-addition and RMSNorm kernel and tunes the tile size, the number of token rows that each GPU thread group processes together. Whereas \texttt{RotQ} and \texttt{RotQ+Fold} encode four rows per tile, \ripEightEight{} encodes one row per tile on the attention side and one or two rows on the \FFN{} side depending on message size. All three implementations apply a Hadamard rotation and transmit one 8-bit integer per value plus one FP32 scale per token, so speed differences arise from execution rather than message size.

\looseness=1 Table~\ref{tab:appendix:ladder} reports every measured setting, including 6-bit configurations. All configurations within a setting run consecutively on the same nodes to avoid node-to-node differences.

\looseness=1 Compression yields larger gains on \lb{} than on \sg{} because \lb{} steps contain more prefill chunks and larger messages. For \DSMoE{} in 2A2F-TP at 64 users, \ripEightEight{} reaches 1.10$\times$ on \lb{} versus 1.00$\times$ on \sg{}. Gains also grow with load because larger batches inflate decode messages, raising the speedup of \DSVL{} in 3A1F-DP on \sg{} from 1.06$\times$ at 576 users to 1.13$\times$ at 1,152. Because 6/6 removes only an additional quarter of the payload, \ripSixSix{} helps most where 8/8 already succeeds. \ripSixSix{} lifts the speedup of \DSVL{} on \lb{} in 2A1F-DP at 448 users from 1.26$\times$ to 1.33$\times$ but trails 8/8 for \DSMoE{} on \sg{} in 2A2F-TP at 64 users, where messages are small. Throughput tracks \TPOT{} within a median gap of 0.02$\times$ because fixed concurrency lets faster decoding admit subsequent requests sooner.

\begin{table*}[t]
\caption{\textit{Median \TPOT{} speedup and output-token throughput relative to BF16 for every setting of the codec comparison on \Hone{}. Bold denotes the best configuration in each setting. $c$ is the number of concurrent users. Higher is better.}}
\label{tab:appendix:ladder}\renewcommand{\arraystretch}{.86}
\centering\scriptsize
\setlength{\tabcolsep}{0pt}
\begin{tabular*}{\textwidth}{@{\extracolsep{\fill}}lllrrrrrrrrrrrrr@{}}
\toprule
 & & & & \multicolumn{6}{c}{Median \TPOT{} speedup ($\times$)} & \multicolumn{6}{c}{Throughput vs. BF16 ($\times$)} \\
\cmidrule(lr){5-10}\cmidrule(lr){11-16}
 & & & & & & & \multicolumn{3}{c}{\riptide{}} & & & & \multicolumn{3}{c}{\riptide{}} \\
\cmidrule(lr){8-10}\cmidrule(lr){14-16}
Model & Layout & Workload & $c$ & \fwdEight{} & \texttt{RotQ} & \texttt{RotQ+Fold} & 8/8 & 6/8 & 6/6 & \fwdEight{} & \texttt{RotQ} & \texttt{RotQ+Fold} & 8/8 & 6/8 & 6/6 \\
\midrule
\DSMoE{} & 2A1F-DP & \LB{} & 64 & $1.05$ & $1.09$ & $1.08$ & $1.09$ & $1.11$ & $\mathbf{1.13}$ & $1.05$ & $1.08$ & $1.07$ & $1.08$ & $1.10$ & $\mathbf{1.12}$ \\
\DSMoE{} & 2A1F-DP & \LB{} & 128 & $1.07$ & $1.12$ & $1.13$ & $1.14$ & $1.15$ & $\mathbf{1.19}$ & $1.06$ & $1.11$ & $1.11$ & $1.13$ & $1.14$ & $\mathbf{1.17}$ \\
\DSMoE{} & 2A1F-DP & \SG{} & 256 & $1.03$ & $1.05$ & $1.03$ & $\mathbf{1.07}$ & $\mathbf{1.07}$ & $\mathbf{1.07}$ & $1.02$ & $1.04$ & $1.01$ & $\mathbf{1.05}$ & $1.04$ & $1.04$ \\
\DSMoE{} & 2A1F-DP & \SG{} & 512 & $1.04$ & $1.11$ & $1.10$ & $1.09$ & $1.12$ & $\mathbf{1.14}$ & $1.04$ & $1.06$ & $1.06$ & $1.05$ & $1.08$ & $\mathbf{1.10}$ \\
\DSMoE{} & 2A2F-TP & \LB{} & 32 & $0.97$ & $1.05$ & $1.06$ & $1.03$ & $1.08$ & $\mathbf{1.10}$ & $0.98$ & $1.05$ & $1.04$ & $1.04$ & $1.04$ & $\mathbf{1.10}$ \\
\DSMoE{} & 2A2F-TP & \LB{} & 64 & $1.02$ & $1.09$ & $1.10$ & $1.10$ & $1.11$ & $\mathbf{1.14}$ & $1.03$ & $1.10$ & $1.09$ & $1.10$ & $1.11$ & $\mathbf{1.12}$ \\
\DSMoE{} & 2A2F-TP & \SG{} & 64 & $0.97$ & $0.97$ & $0.98$ & $\mathbf{1.00}$ & $0.98$ & $0.97$ & $\mathbf{1.00}$ & $0.94$ & $0.99$ & $0.98$ & $0.97$ & $0.95$ \\
\DSMoE{} & 2A2F-TP & \SG{} & 256 & $1.03$ & $1.00$ & $1.00$ & $1.04$ & $\mathbf{1.06}$ & $1.05$ & $1.00$ & $0.97$ & $0.97$ & $0.99$ & $\mathbf{1.03}$ & $1.02$ \\
\DSMoE{} & 3A1F-DP & \LB{} & 64 & $1.08$ & $1.06$ & $1.11$ & $1.06$ & $1.08$ & $\mathbf{1.18}$ & $1.09$ & $1.04$ & $1.08$ & $1.05$ & $1.07$ & $\mathbf{1.18}$ \\
\DSMoE{} & 3A1F-DP & \LB{} & 128 & $1.09$ & $1.11$ & $1.11$ & $1.14$ & $1.13$ & $\mathbf{1.24}$ & $1.09$ & $1.09$ & $1.09$ & $1.12$ & $1.12$ & $\mathbf{1.22}$ \\
\DSMoE{} & 3A1F-DP & \SG{} & 256 & $1.02$ & $1.03$ & $\mathbf{1.06}$ & $1.05$ & $1.03$ & $1.05$ & $1.01$ & $\mathbf{1.04}$ & $1.02$ & $1.01$ & $1.01$ & $\mathbf{1.04}$ \\
\midrule
\DSVL{} & 2A1F-DP & \LB{} & 192 & $1.11$ & $1.20$ & $1.21$ & $1.22$ & $1.24$ & $\mathbf{1.29}$ & $1.10$ & $1.18$ & $1.19$ & $1.20$ & $1.22$ & $\mathbf{1.27}$ \\
\DSVL{} & 2A1F-DP & \LB{} & 320 & $1.09$ & $1.24$ & $1.25$ & $1.24$ & $1.26$ & $\mathbf{1.30}$ & $1.09$ & $1.22$ & $1.24$ & $1.23$ & $1.25$ & $\mathbf{1.29}$ \\
\DSVL{} & 2A1F-DP & \LB{} & 448 & $1.10$ & $1.25$ & $1.26$ & $1.26$ & $1.25$ & $\mathbf{1.33}$ & $1.09$ & $1.23$ & $1.24$ & $1.24$ & $1.24$ & $\mathbf{1.31}$ \\
\DSVL{} & 2A1F-DP & \SG{} & 384 & $1.04$ & $1.05$ & $1.06$ & $1.07$ & $1.05$ & $\mathbf{1.09}$ & $1.02$ & $1.01$ & $0.98$ & $1.00$ & $\mathbf{1.03}$ & $1.02$ \\
\DSVL{} & 2A1F-DP & \SG{} & 512 & $1.03$ & $1.06$ & $1.04$ & $1.08$ & $1.07$ & $\mathbf{1.09}$ & $1.00$ & $1.01$ & $1.00$ & $1.03$ & $1.02$ & $\mathbf{1.05}$ \\
\DSVL{} & 2A1F-DP & \SG{} & 768 & $1.05$ & $1.07$ & $1.07$ & $1.10$ & $\mathbf{1.12}$ & $\mathbf{1.12}$ & $1.03$ & $1.02$ & $1.05$ & $1.07$ & $\mathbf{1.08}$ & $1.07$ \\
\DSVL{} & 2A2F-TP & \LB{} & 160 & $1.05$ & $1.14$ & $0.96$ & $1.08$ & $1.17$ & $\mathbf{1.21}$ & $1.05$ & $1.13$ & $0.96$ & $1.08$ & $1.16$ & $\mathbf{1.19}$ \\
\DSVL{} & 2A2F-TP & \LB{} & 224 & $1.05$ & $1.15$ & $0.94$ & $1.09$ & $1.18$ & $\mathbf{1.21}$ & $1.05$ & $1.13$ & $0.95$ & $1.08$ & $1.17$ & $\mathbf{1.20}$ \\
\DSVL{} & 3A1F-DP & \SG{} & 576 & $1.00$ & $1.08$ & $1.08$ & $1.06$ & $1.07$ & $\mathbf{1.12}$ & $1.00$ & $1.04$ & $1.04$ & $1.06$ & $0.98$ & $\mathbf{1.08}$ \\
\DSVL{} & 3A1F-DP & \SG{} & 768 & $0.99$ & $1.07$ & $1.08$ & $1.07$ & $1.08$ & $\mathbf{1.13}$ & $0.99$ & $1.02$ & $1.03$ & $1.04$ & $1.00$ & $\mathbf{1.08}$ \\
\DSVL{} & 3A1F-DP & \SG{} & 1152 & $1.02$ & $1.10$ & $1.10$ & $1.13$ & $1.12$ & $\mathbf{1.15}$ & $1.00$ & $1.07$ & $1.04$ & $1.03$ & $1.03$ & $\mathbf{1.08}$ \\
\midrule
\QwenThree{} & 2A2F-TP & \LB{} & 32 & $1.04$ & $0.98$ & $0.95$ & $1.08$ & $\mathbf{1.11}$ & $1.03$ & $0.99$ & $1.00$ & $0.95$ & $1.05$ & $\mathbf{1.11}$ & $1.01$ \\
\QwenThree{} & 2A2F-TP & \LB{} & 64 & $1.06$ & $1.11$ & $0.93$ & $1.12$ & $1.13$ & $\mathbf{1.15}$ & $1.05$ & $1.10$ & $0.94$ & $1.12$ & $\mathbf{1.13}$ & $\mathbf{1.13}$ \\
\QwenThree{} & 2A2F-TP & \SG{} & 64 & $0.97$ & $0.98$ & $0.98$ & $\mathbf{1.00}$ & $\mathbf{1.00}$ & $0.99$ & $0.98$ & $0.98$ & $0.96$ & $\mathbf{0.99}$ & $0.98$ & $0.97$ \\
\QwenThree{} & 2A2F-TP & \SG{} & 256 & $1.02$ & $1.05$ & $1.05$ & $\mathbf{1.07}$ & $1.04$ & $0.99$ & $0.98$ & $1.02$ & $0.99$ & $\mathbf{1.06}$ & $1.03$ & $0.99$ \\
\bottomrule
\end{tabular*}

\end{table*}

\subsection{Weight-Folding Decode Time and Memory}
\label{sec:appendix:codec_timing}

\begin{figure}[t]
    \centering
    \includegraphics[width=\linewidth]{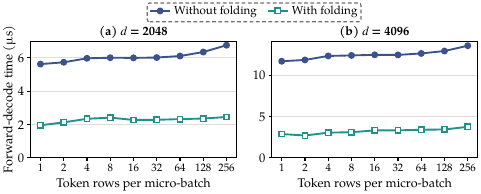}
    \vspace{-2em}
    \caption{\textit{Mean FFN forward-decode time on \Htwo{} with and without weight folding at hidden sizes $d=2048$ and $4096$.}}
    \label{fig:appendix:folding}
    
\end{figure}

Figure~\ref{fig:appendix:folding} compares mean \FFN{} forward-decode time on \Htwo{} with 8-bit activations across 1 to 256 token rows, with and without weight folding. Folding cuts decoding time from 5.6--6.8\,$\mu$s to 2.0--2.5\,$\mu$s at $d=2048$, and from 11.7--13.6\,$\mu$s to 2.7--3.8\,$\mu$s at $d=4096$, because absorbing the inverse rotation into input-projection weights leaves the receiver to only unpack and dequantize. The reduction is larger at $d=4096$ because the inverse rotation processes twice as many values per token.

Table~\ref{tab:appendix:fold_memory} compares total \FFN{} weight memory with and without weight sharing. Without sharing, BF16 steps would require an unfolded copy of the folded weights. The extra copy equals two-thirds of the \FFN{} layer weights in every model because folding transforms each expert's gate and up projections while leaving down projections unchanged and routers are small.

\begin{table}[!b]
\caption{\textit{\FFN{} weight memory across all \FFN{} GPUs. Shared denotes \riptide{}'s single folded set, while Unshared adds the unfolded copy that BF16 steps would otherwise require.}}
\label{tab:appendix:fold_memory}
\centering
\footnotesize
\begin{tabular*}{\columnwidth}{@{\extracolsep{\fill}}lrrr@{}}
\toprule
Model & Shared (GB) & Unshared (GB) & Saved (GB) \\
\midrule
\DSVL{} & 29.83 & 49.72 & 19.89 \\
\DSMoE{} & 30.97 & 51.62 & 20.65 \\
\QwenThree{} & 58.01 & 96.69 & 38.68 \\
\QwenThreeSix{} & 64.72 & 107.88 & 43.16 \\
\Mixtral{} & 90.20 & 150.33 & 60.13 \\
\bottomrule
\end{tabular*}
\vspace{0.9\baselineskip}

\end{table}

\renewcommand{\dbltopfraction}{0.9}\renewcommand{\textfraction}{0.05}\renewcommand{\bottomfraction}{0.5}
\section{Rate Controller Evaluation}
\label{sec:appendix:controller}

\suppressfloats[t]
\begin{figure}[!b]
\centering
\includegraphics[width=\linewidth]{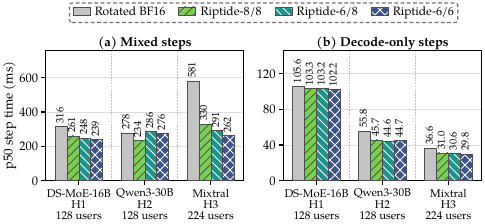}
\vspace{-2em}
\caption{\textit{Median step time of each fixed mode on LongBench for the sweeps shown in Figure~\ref{fig:eval_controller}(a--c).}}
\label{fig:appendix:steptime}
\end{figure}

\subsection{Budget Sweeps}
\label{sec:appendix:sweeps}

\looseness=1 Figure~\ref{fig:appendix:steptime} reports the median step time of each fixed mode in the \S\ref{sec:eval:controller} budget sweeps, which evaluate the higher of two user counts. A step is mixed whenever any attention GPU processes prefill tokens, because all attention GPUs advance together. Mixed steps achieve the largest reductions in step time because they carry prefill chunks and the largest messages. For \Mixtral{}, median mixed step time drops from 581\,ms with rotated BF16 to 330\,ms with 8/8 and 262\,ms with 6/6, whereas decode-only steps shorten only from 37 to 30\,ms. For \QwenThree{}, median mixed step time is 278\,ms with rotated BF16 and 234\,ms with 8/8, but 286\,ms with 6/8 and 276\,ms with 6/6, making 8/8 the fastest. For \DSMoE{}, mixed step time drops steadily from 316\,ms with rotated BF16 to 261\,ms with 8/8 and 239\,ms with 6/6 while decode-only steps vary by at most 3.4\,ms, making 6/6 the fastest.

\begin{figure*}[t]
\centering
\includegraphics[width=\textwidth]{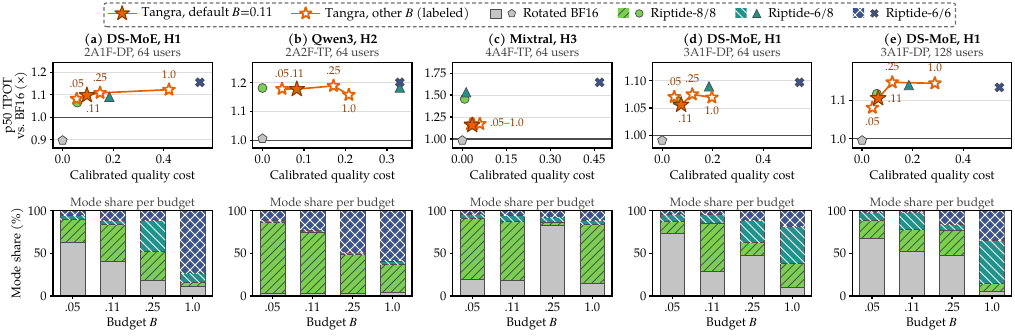}
\vspace{-2.5em}
\caption{\textit{Budget sweeps on LongBench at 64 users in (a--d) and 128 users in (e), with $B$ labeled next to each star. Higher and further left is better.}}
\label{fig:appendix:sweep_more}

\end{figure*}

{\tightpar{}Figure~\ref{fig:appendix:sweep_more} shows additional budget sweeps at 64 users for \DSMoE{}, \QwenThree{}, and \Mixtral{} in (a--c), and for \DSMoE{} with 3A1F-DP at 64 and 128 users in (d,~e). The top row plots speed against calibrated cost, and the bottom row shows mode shares. Table~\ref{tab:appendix:sweep_costs} lists each mode's calibrated cost, averaging its \PPL{} increase over \wt{}, \sg{}, and \gsm{} relative to rotated BF16, so zero indicates no measurable \PPL{} increase. Consequently, a single budget permits different modes across models. At $B=0.11$, \Mixtral{} can freely use 8/8 and 6/8, whereas \DSMoE{} can use only 8/8 without mixing in cheaper steps. For \QwenThree{}, 6/8 and 6/6 share one cost because calibration averages neighboring modes whose estimates appear out of order, preventing measurement noise from making stronger compression seem cheaper.\par}

\begin{figure*}[t]
\centering
\includegraphics[width=\textwidth]{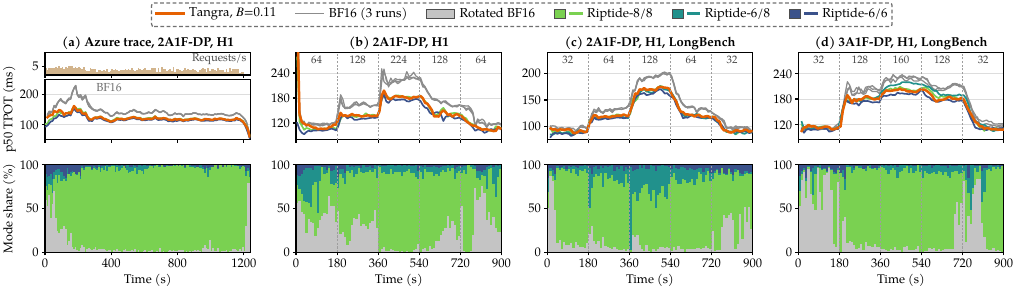}
\vspace{-2.5em}
\caption{\textit{Median TPOT at top and mode shares at bottom for }\DSMoE{}\textit{ over the Azure trace in (a) and stepped loads in (b--d). Numbers inside panels denote concurrent users.}}
\label{fig:appendix:stepped}
\end{figure*}

\looseness=1 \textbf{\DSMoE{}.}
Mode costs rise gradually, so larger budgets shift steps from rotated BF16 and 8/8 toward 6-bit modes to lower latency. In Figure~\ref{fig:appendix:sweep_more}(a), the share of 6/6 grows from 6\% at $B=0.05$ to 73\% at $B=1.0$. At $B=0.05$, 63\% of steps run in rotated BF16 because every compressed mode exceeds that budget and requires zero-cost steps to offset it. On 2A1F-DP at $B=0.11$, the controller beats fixed 6/8 at roughly half the cost across both loads, achieving 1.10$\times$ versus 1.09$\times$ at 64 users and 1.14$\times$ versus 1.10$\times$ at 128 users. On 3A1F-DP in Figure~\ref{fig:appendix:sweep_more}(d, e), modes lie closer together. The controller reaches 1.06--1.07$\times$ at 64 users versus 1.10$\times$ for the fastest fixed mode, and matches the fastest fixed mode at 128 users with $B=0.25$ at 1.15$\times$ and 1.14$\times$, respectively. Because the budget targets average cost, finite runs can slightly exceed it, as 2A1F-DP does at 64 users with a cost of 0.056 at $B=0.05$.

\looseness=1 \begin{table}[!b]
\centering\footnotesize
\caption{\textit{Calibrated quality cost of each mode relative to rotated BF16, the 16/16 mode.}}
\label{tab:appendix:sweep_costs}
\begin{tabular}{lrrrr}
\toprule
Model & 16/16 & 8/8 & 6/8 & 6/6 \\
\midrule
\DSMoE{} & 0 & 0.0584 & 0.1851 & 0.5427 \\
\QwenThree{} & 0 & 0 & 0.331 & 0.331 \\
\Mixtral{} & 0 & 0.008 & 0.013 & 0.468 \\
\bottomrule
\end{tabular}
\end{table}

\textbf{\QwenThree{}.}
In Figure~\ref{fig:appendix:sweep_more}(b), fixed 8/8 incurs zero relative cost while reaching 1.18$\times$ at 64 users and 1.21$\times$ at 128 users, allowing the controller to use 8/8 freely at every budget and stay within 3\% of fixed 8/8 speed. At 128 users, 6/8 and 6/6 lose most of their speedup over BF16 due to added NCCL send and receive time. Payload size alone therefore does not predict the fastest mode, motivating the controller's reliance on measured step times.

\textbf{\Mixtral{}.}
Controller gains grow as more steps are observed. At 224 users, the controller reaches 1.73--1.91$\times$. At 64 users in Figure~\ref{fig:appendix:sweep_more}(c), the controller reaches 1.16--1.17$\times$, versus 1.46--1.65$\times$ for fixed compressed modes, because mixed steps span many step buckets and 93--97\% remain in exploration during measurement. Exploration compares each candidate against rotated BF16, \Mixtral{}'s sole zero-cost mode, whose mixed steps are substantially slower. The high rotated-BF16 share at $B=0.25$ barely affects latency because it occurs in short decode-only steps whose times differ little across modes, changing total decode time by only about 0.1\,s across budgets.

\subsection{Trace Replay and Stepped Loads}
\label{sec:appendix:stepped}

\begin{table*}[t]
\centering
\caption{\textit{Offline perplexity across five models and datasets evaluated on \Hthree{}. The BF16 column shows absolute \PPL{}, while compression columns show percent changes with paired 95\% bootstrap confidence intervals. DeepSeek results also compress the dense first layer.}}
\label{tab:appendix:ppl}\renewcommand{\arraystretch}{.88}
\scriptsize
\setlength{\tabcolsep}{4pt}
\begin{tabular}{llrrrrr}
\toprule
Model & Dataset & BF16 & \fwdEight{} & \ripEightEight{} & \ripSixEight{} & \ripSixSix{} \\
\midrule
\DSVL{} & \wt{} & 11.615 & $-0.038\;[-0.128, +0.062]$ & $-0.041\;[-0.164, +0.084]$ & $+0.164\;[-0.017, +0.356]$ & $+0.790\;[+0.532, +1.062]$ \\
 & \sg{} & 3.739 & $+0.077\;[+0.016, +0.145]$ & $+0.065\;[+0.003, +0.125]$ & $+0.221\;[+0.119, +0.329]$ & $+0.443\;[+0.333, +0.546]$ \\
 & \gsm{} & 4.619 & $+0.066\;[-0.020, +0.143]$ & $+0.086\;[-0.021, +0.195]$ & $+0.103\;[-0.047, +0.242]$ & $+0.520\;[+0.297, +0.752]$ \\
 & \human{} & 2.743 & $-0.023\;[-0.079, +0.036]$ & $+0.032\;[-0.038, +0.102]$ & $+0.200\;[+0.097, +0.315]$ & $+0.470\;[+0.319, +0.626]$ \\
 & \lb{} & 6.552 & $-0.011\;[-0.060, +0.038]$ & $-0.003\;[-0.052, +0.047]$ & $+0.145\;[+0.077, +0.206]$ & $+0.353\;[+0.260, +0.442]$ \\
\midrule
\DSMoE{} & \wt{} & 11.249 & $+0.016\;[-0.077, +0.104]$ & $-0.031\;[-0.160, +0.089]$ & $+0.277\;[+0.111, +0.455]$ & $+0.624\;[+0.348, +0.919]$ \\
 & \sg{} & 3.634 & $-0.022\;[-0.075, +0.026]$ & $+0.045\;[-0.013, +0.106]$ & $+0.186\;[+0.098, +0.274]$ & $+0.364\;[+0.218, +0.511]$ \\
 & \gsm{} & 4.454 & $+0.001\;[-0.084, +0.089]$ & $+0.054\;[-0.046, +0.162]$ & $+0.319\;[+0.185, +0.458]$ & $+0.609\;[+0.367, +0.846]$ \\
 & \human{} & 2.715 & $-0.073\;[-0.166, +0.016]$ & $+0.082\;[-0.022, +0.186]$ & $+0.098\;[-0.001, +0.194]$ & $+0.742\;[+0.563, +0.914]$ \\
 & \lb{} & 6.312 & $-0.014\;[-0.066, +0.039]$ & $+0.024\;[-0.033, +0.084]$ & $+0.114\;[+0.028, +0.199]$ & $+0.386\;[+0.275, +0.500]$ \\
\midrule
\QwenThree{} & \wt{} & 14.449 & $+0.248\;[-0.213, +0.676]$ & $+0.046\;[-0.389, +0.431]$ & $-0.300\;[-0.839, +0.227]$ & $+0.168\;[-0.559, +0.805]$ \\
 & \sg{} & 3.631 & $-0.011\;[-0.142, +0.121]$ & $-0.064\;[-0.188, +0.063]$ & $+0.006\;[-0.116, +0.143]$ & $+0.251\;[+0.050, +0.457]$ \\
 & \gsm{} & 3.370 & $-0.431\;[-1.535, +0.728]$ & $-0.054\;[-1.098, +1.034]$ & $+0.427\;[-1.032, +1.780]$ & $+1.164\;[-0.230, +2.656]$ \\
 & \human{} & 2.298 & $-0.052\;[-0.388, +0.299]$ & $-0.033\;[-0.408, +0.385]$ & $+0.459\;[-0.120, +1.031]$ & $+0.725\;[+0.104, +1.335]$ \\
 & \lb{} & 7.235 & $-0.073\;[-0.174, +0.023]$ & $+0.016\;[-0.073, +0.097]$ & $-0.077\;[-0.197, +0.042]$ & $+0.294\;[+0.163, +0.439]$ \\
\midrule
\QwenThreeSix{} & \wt{} & 9.951 & $-0.002\;[-0.230, +0.235]$ & $+0.068\;[-0.138, +0.290]$ & $+0.178\;[-0.102, +0.439]$ & $+0.472\;[+0.162, +0.775]$ \\
 & \sg{} & 3.597 & $+0.159\;[-0.256, +0.673]$ & $+0.298\;[-0.003, +0.650]$ & $+0.391\;[-0.087, +1.031]$ & $+0.269\;[-0.253, +0.915]$ \\
 & \gsm{} & 2.215 & $+0.073\;[-0.196, +0.346]$ & $+0.049\;[-0.167, +0.250]$ & $+0.325\;[-0.014, +0.673]$ & $+0.414\;[+0.021, +0.784]$ \\
 & \human{} & 1.448 & $-0.002\;[-0.159, +0.147]$ & $+0.220\;[+0.039, +0.397]$ & $+0.247\;[+0.025, +0.465]$ & $+0.209\;[-0.075, +0.463]$ \\
 & \lb{} & 5.964 & $+0.037\;[-0.037, +0.114]$ & $+0.050\;[-0.014, +0.117]$ & $+0.060\;[-0.050, +0.169]$ & $+0.023\;[-0.088, +0.146]$ \\
\midrule
\Mixtral{} & \wt{} & 7.183 & $+0.004\;[-0.158, +0.184]$ & $-0.092\;[-0.252, +0.065]$ & $+0.026\;[-0.224, +0.292]$ & $+0.603\;[+0.348, +0.851]$ \\
 & \sg{} & 2.877 & $+0.020\;[-0.049, +0.091]$ & $+0.099\;[+0.024, +0.171]$ & $+0.215\;[+0.128, +0.300]$ & $+0.256\;[+0.122, +0.392]$ \\
 & \gsm{} & 3.780 & $-0.066\;[-0.165, +0.027]$ & $+0.036\;[-0.076, +0.154]$ & $-0.047\;[-0.195, +0.095]$ & $+0.209\;[+0.003, +0.406]$ \\
 & \human{} & 2.754 & $+0.057\;[-0.007, +0.122]$ & $-0.191\;[-0.270, -0.115]$ & $+0.002\;[-0.121, +0.112]$ & $-0.414\;[-0.578, -0.254]$ \\
 & \lb{} & 4.596 & $-0.022\;[-0.073, +0.029]$ & $-0.026\;[-0.086, +0.038]$ & $+0.065\;[-0.003, +0.139]$ & $+0.314\;[+0.217, +0.426]$ \\
\bottomrule
\end{tabular}
\end{table*}

Figure~\ref{fig:appendix:stepped} extends Figure~\ref{fig:eval_controller}(d) with the Azure conversation trace and three stepped loads on \Hone{}, all running \DSMoE{} at $B=0.11$. In stepped loads, the share of rotated BF16 drops as users arrive and rises as they depart. From initial phase to peak, this share declines from 39\% to 2\% in (b), from 11\% to 5\% in (c), and from 66\% to 3\% in (d), because larger batches send larger messages where compression saves more time.

\textbf{Azure trace.}
In Figure~\ref{fig:appendix:stepped}(a), the controller achieves 1.16$\times$, within 4\% of the latency of fixed-precision \ripSixSix{} at 1.20$\times$, while cutting calibrated cost by 7.8$\times$, from 0.543 to 0.070, by running 85\% of steps in 8/8. The controller favors 8/8 because estimated gains of 6-bit modes lie within the tie tolerance, so their higher cost buys no measurable speedup. In one decode-only bucket, for example, 6/8 and 6/6 offer estimated gains of 0.5\% and 1.0\%, respectively, below the 1.6--2.3\% tolerance. Gains over BF16 peak early in the trace when arrival rates and batch sizes spike, where BF16 \TPOT{} climbs to 229\,ms while the controller stays below 162\,ms.

\textbf{Peak load.}
The controller tracks the compressed fixed modes across every load shift. In Figure~\ref{fig:appendix:stepped}(b), it matches \ripEightEight{} at 1.23$\times$ at 224 users, compared with 1.28$\times$ for \ripSixSix{}, at a cost of 0.073 because 8/8 handles most peak steps while 6-bit modes would exceed the budget if used exclusively. On \lb{} with 2A1F-DP in Figure~\ref{fig:appendix:stepped}(c), the controller reaches 1.14$\times$ at 128 users, versus 1.15$\times$ for \ripEightEight{} and 1.20$\times$ for \ripSixSix{}, with phase costs between 0.070 and 0.108. With 3A1F-DP in Figure~\ref{fig:appendix:stepped}(d), it reaches 1.13$\times$ at 160 users, versus 1.11$\times$ for \ripEightEight{} and 1.18$\times$ for \ripSixSix{}, at a cost of 0.068. It runs 90\% of steps in 8/8 because 8/8 delivers most of 6/6's speedup at roughly a tenth of its cost.

\textbf{Light load.}
In Figure~\ref{fig:appendix:stepped}(b), the controller maintains at least 0.94$\times$ the speed of \ripSixSix{} in every phase, with the lowest ratio in the initial 64-user phase where many early steps still use rotated BF16.

\subsection{Mode-Switching Overhead}
\label{sec:appendix:switching}

{\tightpar{}The controller switches modes on 25\% of steps across the \DSMoE{} runs on \Hone{} covering the Azure trace, two stepped loads, and a budget sweep. We compare steps following a mode switch against steps retaining the prior mode, matching on mode, load, and step bucket. Decode-only steps are also matched on the previous step's bucket, yielding a median difference of 0.004\,ms with a 95\% \texttt{CI} of $-0.037$ to 0.067\,ms. Mixed steps are additionally matched on token count within a bucket, and steps following a switch are 0.33\% shorter at the median. Neither result indicates switching overhead because all modes share the same weights and buffers, and decode-only steps simply select another captured CUDA graph.\par}

\subsection{Learning over a Longer Workload}
\label{sec:appendix:learning}

\begin{figure}[!b]
\centering
\includegraphics[width=\columnwidth]{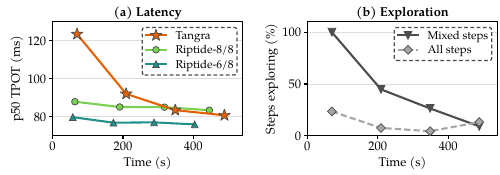}
\vspace{-2.5em}
\caption{\textit{Extended }\Mixtral{}\textit{ workload with 4A4F-TP on \Hthree{} at 64 users across four equal time windows at $B=0.11$.}}
\label{fig:appendix:learning}
\end{figure}

\begin{figure}[t]
\centering
\includegraphics[width=\columnwidth]{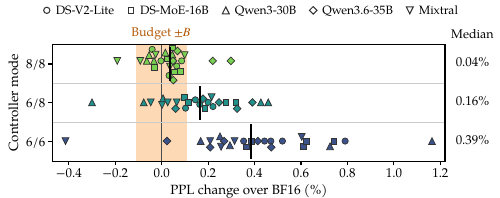}
\vspace{-2em}
\caption{\textit{Offline \PPL{} change relative to BF16. Each model has one marker per dataset, and black lines denote medians.}}
\label{fig:budget}

\end{figure}

{\tightpar{}Figure~\ref{fig:appendix:learning} reports median \TPOT{} and exploration share across four equal time windows for the 64-user \Mixtral{} setting at 1{,}024 requests per configuration, four times the sweep length, starting from the first request.\par}

{\tightpar{}The share of mixed steps in exploration drops from 100\% in the opening window to 9\% in the final window, while controller \TPOT{} declines from 123.6 to 80.7\,ms. In the final window, the controller is 1.03$\times$ faster than fixed 8/8 and reaches 0.94$\times$ the speed of fixed 6/8. Because the request mix also shifts over time, not all of this gain stems from learning. New step buckets for small decode batches appear as the last requests finish, raising overall exploration share to 13\% at the end.\par}

\section{Output Quality}
\label{sec:appendix:quality}

\subsection{Perplexity}
\label{sec:appendix:ppl}

\begin{figure*}[t]
\centering
\includegraphics[width=\textwidth]{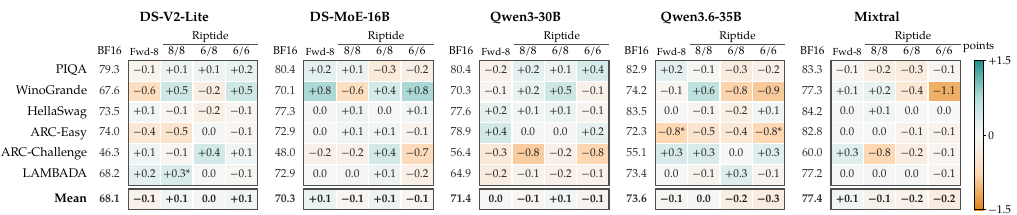}
\vspace{-2em}
\caption{\textit{Offline zero-shot accuracy. BF16 columns denote accuracy in percent, and colored cells denote change from BF16 in percentage points. $*$ denotes a significant change with $p<0.05$ under a paired two-sided exact McNemar test. PIQA, HellaSwag, and ARC use length-normalized accuracy, and Mean denotes the unweighted task average.}}
\label{fig:appendix:zeroshot}
\end{figure*}

{\tightpar{}Table~\ref{tab:appendix:ppl} lists perplexity across five models and five datasets, each comprising 96 texts of 64--512 tokens with paired 95\% bootstrap confidence intervals. For \fwdEight{}, all intervals except one span zero. On DeepSeek models, moving from 6/8 to 6/6 increases \PPL{} more than moving from 8/8 to 6/8 because 6/6 reduces precision in the more sensitive return direction, as shown in \S\ref{sec:char:dir}. Confidence intervals are widest for \QwenThree{} on \gsm{}, making its 1.16\% increase indistinguishable from zero.\par}

\phantomsection\label{sec:appendix:budget}\textbf{Default quality budget.} Figure~\ref{fig:budget} plots the \PPL{} changes from Table~\ref{tab:appendix:ppl} for the three compressed modes against the default budget $B=0.11$ from \S\ref{sec:method}, shown as a shaded band. Median \PPL{} changes are 0.04\%, 0.16\%, and 0.39\% for 8/8, 6/8, and 6/6, respectively. Most 8/8 changes fall within $\pm B$ with confidence intervals spanning zero, whereas 6/6 exceeds $B$ on nearly every model and dataset and must be interleaved with lower-cost modes. We avoid a smaller default because the median half-width of the 8/8 intervals is also 0.11\%, near the smallest change the \PPL{} test can resolve.

\subsection{Zero-Shot Accuracy}
\label{sec:appendix:zeroshot}

{\tightpar{}Because \PPL{} evaluates token probabilities, we also test whether compression alters the answers a model selects. Figure~\ref{fig:appendix:zeroshot} shows accuracy changes across six zero-shot tasks. Across five models and four compression configurations, three of 120 paired comparisons against BF16 yield $p<0.05$ without multiple-comparison correction. \DSVL{} gains 0.33 percentage points on LAMBADA with \ripEightEight{}, while \QwenThreeSix{} loses 0.76 points on ARC-Easy with both \fwdEight{} and \ripSixSix{}. Most comparisons show no significant change, and every six-task mean remains within 0.3 points of BF16 because token probabilities can shift without changing the top answer.\par}

\subsection{Forward vs. Return 6-Bit Precision}
\label{sec:appendix:widths}

\begin{figure}[!b]
\centering
\includegraphics[width=\linewidth]{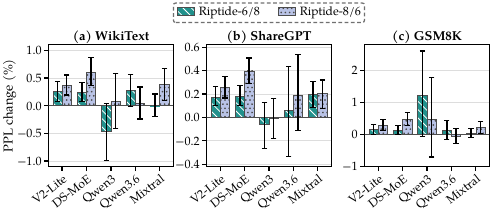}
\vspace{-2em}
\caption{\textit{Percent change in perplexity (\PPL{}) relative to BF16 when \riptide{} lowers one direction to 6 bits on \Hone{}, with 95\% \texttt{CI}s.}}
\label{fig:appendix:widths}
\end{figure}

\begin{figure}[t]
\centering
\includegraphics[width=\linewidth]{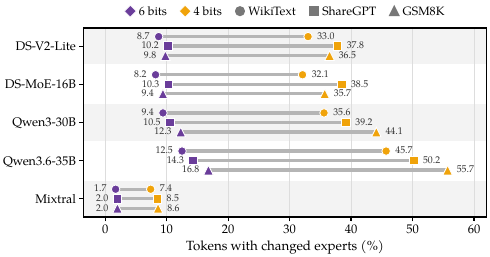}
\vspace{-2em}
\caption{\textit{Percent of tokens whose selected experts change at 6 or 4 forward bits, averaged across \MoE{} layers.}}
\label{fig:appendix:routing}
\end{figure}

{\tightpar{}Figure~\ref{fig:appendix:widths} compares \ripSixEight{} with \texttt{Riptide-8/6}, which transfer identical byte volumes. \ripSixEight{} preserves quality better for \DSMoE{} across all three datasets and for \Mixtral{} on \wt{} and \gsm{} because their return directions are more sensitive to quantization error, as shown in \S\ref{sec:char:dir}, and \ripSixEight{} keeps returns at 8 bits. On \gsm{}, for instance, \ripSixEight{} raises \DSMoE{} \PPL{} by 0.14\% versus 0.48\% for \texttt{Riptide-8/6}. Elsewhere, paired differences are indistinguishable from zero, including \QwenThree{} on \gsm{} where intervals are widest, so \ripSixEight{} sacrifices no measurable quality there. The controller therefore exposes 6/8 rather than 8/6.\par}

\subsection{Routing Changes}
\label{sec:appendix:routing}

{\tightpar{}By perturbing router inputs, forward quantization can alter which experts a token selects. Figure~\ref{fig:appendix:routing} shows how often this occurs. In each \MoE{} layer, we quantize the uncompressed router input and count tokens whose selected expert set changes, isolating the effect of that layer's own transfer. At 6 bits, 83--92\% of tokens per dataset retain all selected experts on DeepSeek and Qwen models and 98\% on \Mixtral{}, because router-score error stays smaller than the gap between the lowest-scoring selected expert and the highest-scoring unselected expert. \Mixtral{} is most stable because it selects only two experts per token, versus six or eight in the other models, and a set counts as changed if any single expert differs. At 4 bits, each value has at most 16 levels instead of 64, making expert changes 3.3 to 4.4 times as frequent.\par}

\end{document}